\documentclass[aps,prd,twocolumn,superscriptaddress,nofootinbib,longbibliography]{revtex4-2}
\usepackage[T1]{fontenc}
\usepackage{amsmath}
\usepackage{graphicx,txfonts,booktabs}
\usepackage[colorlinks=true,linkcolor={[rgb]{0.75,0,0}},citecolor=blue,urlcolor=blue]{hyperref}
\pdfinfoomitdate=1 \pdftrailerid{} \pdfsuppressptexinfo=-1
\hypersetup{pdftitle={},pdfauthor={},pdfsubject={},pdfkeywords={},pdfcreator={},pdfproducer={}}
\newcommand{\hMpc}{\,h^{-1}\mathrm{Mpc}}
\newcommand{\Dth}{\Delta_{\rm th}}
\newcommand{\Reff}{R_{\rm eff}}
\newcommand{\Rshot}{R_{\rm shot}}
\newcommand{\tablefoot}[1]{\par\vspace{3pt}\parbox{\linewidth}{\footnotesize\leftskip=0pt\rightskip=0pt\parfillskip=0pt plus 1fil\relax #1}}

\allowdisplaybreaks[1]
\makeatletter

\def\@seccntformat#1{\csname the#1\endcsname\hskip0.7em}
\def\section{\@startsection{section}{1}{\z@}{3.0ex \@plus1ex \@minus .3ex}{1.2ex}{\normalfont\large\sffamily\bfseries\raggedright}}
\def\@hangfrom@section#1#2#3{\@hangfrom{#1#2}#3}
\def\@hangfroms@section#1#2{#1#2}
\def\subsection{\@startsection{subsection}{2}{\z@}{2.4ex \@plus.8ex \@minus .2ex}{0.8ex}{\normalfont\normalsize\sffamily\bfseries\raggedright}}
\def\subsubsection{\@startsection{subsubsection}{3}{\z@}{1.8ex \@plus.5ex \@minus .2ex}{0.6ex}{\normalfont\normalsize\sffamily\itshape\raggedright}}
\def\figurename{Figure}\def\tablename{Table}
\renewcommand\thetable{\arabic{table}}
\def\fnum@figure{{\sffamily\bfseries\figurename~\thefigure}}
\def\fnum@table{{\sffamily\bfseries\tablename~\thetable}}
\def\@caption@fignum@sep{\quad}
\def\frontmatter@title@format{\LARGE\sffamily\bfseries\raggedright\parskip\z@skip}
\makeatother
\setcitestyle{authoryear,round,aysep={},yysep={,}}

\begin{document}
\title{High-redshift cosmic voids traced by DESI quasars: Statistical and CMB lensing analysis}

\author{Mart\'in G. Richarte}
\email{martin@df.uba.ar (corresponding author)}
\affiliation{Centro de Ci\^encias Naturais e Humanas, Universidade Federal do ABC, Santo Andr\'e, SP, Brazil}
\affiliation{Departamento de F\'isica, Facultad de Ciencias Exactas y Naturales, Universidad de Buenos Aires, Buenos Aires, Argentina}
\author{Diego G. Lambas}
\email{diego.garcia.lambas@unc.edu.ar}
\affiliation{Instituto de Astronom\'ia Te\'orica y Experimental (IATE), CONICET-UNC,\\ Laprida 854, X5000BGR C\'ordoba, Argentina}
\affiliation{Observatorio Astron\'omico de C\'ordoba (OAC), Universidad Nacional de C\'ordoba,\\ Laprida 854, X5000BGR C\'ordoba, Argentina}
\author{Andr\'es N. Ruiz}
\email{andres.ruiz@unc.edu.ar}
\affiliation{Instituto de Astronom\'ia Te\'orica y Experimental (IATE), CONICET-UNC,\\ Laprida 854, X5000BGR C\'ordoba, Argentina}
\affiliation{Observatorio Astron\'omico de C\'ordoba (OAC), Universidad Nacional de C\'ordoba,\\ Laprida 854, X5000BGR C\'ordoba, Argentina}
\author{Facundo Toscano}
\email{facundo.toscano@mi.unc.edu.ar}
\affiliation{Instituto de Astronom\'ia Te\'orica y Experimental (IATE), CONICET-UNC,\\ Laprida 854, X5000BGR C\'ordoba, Argentina}
\date{\today}

\begin{abstract}
We study the gravitational lensing of the cosmic microwave background (CMB) by cosmic voids traced by the 706\,723 quasars of the first data release (DR1) of the Dark Energy Spectroscopic Instrument (DESI) at $1<z<2$, close to the peak of the lensing kernel. Since quasars are sparse tracers, many voids arise from Poisson fluctuations, and we calibrate this population with random catalogs and eight DR1 mocks. The refined Popcorn finder provides 1245 voids, $583\pm35$ of them in excess of random controls, and a tomographic finder adds 1825 two-dimensional voids. Stacking the convergence maps of the fourth Planck release (PR4) and of the sixth data release of the Atacama Cosmology Telescope (ACT DR6), with covariances from 400 simulations per map, we detect CMB lensing by quasar voids at $7.5\sigma$, with amplitude $A=1.09\pm0.14$ relative to a template built from the quasar profile and the linear quasar bias, consistent with the $\Lambda$ cold dark matter ($\Lambda$CDM) model. This gives $S_8=0.92\pm0.16$ at $z\simeq1.5$, in agreement with Planck and with galaxy weak lensing, and null tests show no spurious signal. The matter profile of the voids has central contrast $\delta_c=-0.21\pm0.05$ and compensation radius $r_s=(1.34\pm0.16)\,\Reff$, as in an AbacusSummit box, and implies a quasar bias inside voids $b_v\simeq2.5$. The 16\,557 smaller Sparkling spherical voids produce a positive convergence, with amplitude $0.59\pm0.19$, as expected for overcompensated voids. We find that the significance depends on the tracer density and not on the quasar luminosity. We conclude that quasar voids at $z>1$ lens the CMB as $\Lambda$CDM predicts, and that the number of real voids in future quasar surveys will be set by their density.
\end{abstract}

\maketitle

\section{Introduction}\label{sec:intro}

The current paradigm of structure formation assumes that structures grow by gravitational instability from small primordial fluctuations. According to this scenario, voids arise as matter flows away from primordial underdense perturbations toward filaments and walls, and these nearly empty regions occupy most of the volume of the Universe. Voids were first found in early redshift surveys \citep{GregoryThompson1978,Kirshner1981}, and the Two-degree Field Galaxy Redshift Survey (2dFGRS) and the Sloan Digital Sky Survey (SDSS) turned them into a statistical population \citep{HoyleVogeley2004,Ceccarelli2006,Sutter2012}. It is well known that voids expand and push matter onto their walls \citep{Sheth2004}, and in simulations of the $\Lambda$ cold dark matter ($\Lambda$CDM) model they have nearly empty interiors and compensating walls \citep{Padilla2005,Ceccarelli2013,Hamaus2014}. Finders search for empty spheres \citep{Padilla2005}, for basins of the density field \citep{Neyrinck2008}, or for unions of spheres \citep{Paz2023}, and they return different catalogs from the same tracers \citep{Colberg2008}. The void size function, the Alcock--Paczynski test, and the void--galaxy cross-correlation constrain dark energy, modified gravity, the neutrino mass, and the growth rate \citep{LavauxWandelt2012,Pisani2015,Massara2015,Cai2016,Hamaus2016,Kreisch2019,Nadathur2019,Hamaus2020,Contarini2022,Correa2022}, and voids move coherently with the large-scale flow \citep{Lambas2016,Lares2017}. However, all these applications require the matter deficit of a void, which a redshift survey does not measure directly, since the relation between the deficit of tracers and that of matter depends on the bias of the tracers, on their discreteness, and on the definition of the void.

Gravitational lensing, on the other hand, measures the matter directly. The weak lensing of background galaxies by stacked voids was predicted to be measurable in large surveys \citep{Krause2013}; it was first detected in SDSS \citep{Melchior2014,Clampitt2015} and later in the Dark Energy Survey (DES) \citep{Sanchez2017}. The cosmic microwave background (CMB) is the most distant possible source plane, and its lensing convergence $\kappa$ integrates the matter field out to the last-scattering surface. The same observable has traced the extended mass around galaxy clusters \citep{Toscano2023} and the excess of matter around quasar pairs \citep{Richarte2025pairs}. \citet{Cai2017} detected the lensing signal of voids in the Baryon Oscillation Spectroscopic Survey (BOSS) in the Planck convergence map at $3.2\sigma$, and \citet{Raghunathan2020} reached $5.3\sigma$ with voids of the BOSS constant-mass (CMASS) sample and Planck 2018. Two-dimensional voids in DES gave an amplitude $A=0.72\pm0.17$ relative to simulations in Year 1 \citep{Vielzeuf2021} and $A=0.79\pm0.12$ in Year 3, with a combined void and supercluster amplitude of $0.82\pm0.08$ \citep{Kovacs2022}. These values suggested a lensing signal weaker than in $\Lambda$CDM, but a reanalysis of the DES Year 3 (Y3) data with an adapted filter found $A=1.02\pm0.17$ \citep{Demirbozan2024}, and voids of luminous red galaxies (LRGs) in the Wide-field Infrared Survey Explorer (WISE) and the Panoramic Survey Telescope and Rapid Response System (Pan-STARRS) \citep{CamachoCiurana2024} and in the Legacy Imaging Surveys of the Dark Energy Spectroscopic Instrument (DESI) \citep{Sartori2025}, the latter calibrated with spectroscopic mocks, gave amplitudes consistent with unity, $A=1.016\pm0.054$ in the last case.

All of these measurements use voids traced by galaxies or clusters at $z\lesssim1$. The CMB-lensing kernel, however, peaks near $z\simeq2$. A lens deflects the CMB photons most efficiently when it lies far from both the observer and the source plane, and the factor $\chi(\chi_*-\chi)$ of the kernel (Eq.~\ref{eq:kernel}) is largest halfway to $\chi_*$; with the growth of $(1+z)$ the kernel per unit redshift peaks at $z\simeq1.9$. Most of the lensing signal therefore comes from a redshift range that galaxy surveys sample only sparsely. Quasars are the only spectroscopic tracer that covers this range across a wide area, and voids have been identified in quasars of the extended BOSS (eBOSS) up to $z=2.2$ and used to measure redshift-space distortions \citep{Aubert2022}. At the opposite end of the density range, physical quasar pairs in the first DESI data release (DR1) trace protoclusters at $z\approx2$ \citep{Richarte2026pairs}. Nevertheless, the CMB-lensing signal of quasar voids has not been studied so far, the main difficulty being the low number density of quasars. Even after the large increase in density brought by DESI \citep{DESI2016,DESI2025}, quasars at $1<z<2$ are separated by more than $30\hMpc$, comparable to the size of the voids of interest. Any void finder then returns a mixture of genuine underdensities and spurious underdensities produced by Poisson fluctuations (shot noise) in the tracer counts, and the lensing signal of the second population is not zero, because a tracer underdensity is still slightly more likely to lie in a region with less matter. Therefore, the fraction of spurious voids has to be measured, and the lensing prediction has to include them.

The CMB-lensing maps now available make this measurement possible. The reconstruction of the fourth Planck release (PR4) covers most of the sky with low noise on degree scales \citep{Carron2022}, and that of the sixth data release (DR6) of the Atacama Cosmology Telescope (ACT) has lower noise on arcminute scales over a quarter of the sky \citep{Madhavacheril2024,Qu2024}. Quasar voids at $1<z<2$ subtend about one degree, so both maps are sensitive to them, and their noise is nearly independent. The size of the expected signal follows from Eq.~(\ref{eq:kappa}): a void of radius $R\simeq60\hMpc$ with a mean matter contrast $\delta_m\simeq-0.2$ removes a column of matter $2R\delta_m$, and at $z=1.5$, where the kernel is $W_\kappa\simeq2.7\times10^{-4}\,h\,{\rm Mpc}^{-1}$, this gives $\kappa\simeq2W_\kappa R\,\delta_m\simeq-7\times10^{-3}$ at the center. Half of the voids of a sparse tracer are not real, and the filter that suppresses the noise of the map removes part of the signal, so the stacked convergence is about $10^{-3}$, far below the noise of a single void, and a detection requires a stack of more than a thousand voids together with a precise model of what is stacked. The same stack also constrains the shape of the matter profile, from the depth of the void interior to the height of the surrounding wall, which a measurement of the void abundance alone cannot provide. At $z>1$ this profile has not yet been measured with lensing, and it is the quantity that connects the quasar voids to the matter field.

In this work we study the CMB-lensing signal of voids traced by the DESI DR1 quasars at $1<z<2$ with the aim of comparing it with the $\Lambda$CDM expectation. For this purpose we use two complementary void definitions. The refined Popcorn finder \citep{Paz2023,Schachner2026}, which builds voids as unions of spheres below an integrated density threshold, is run with a minimum radius set by the shot-noise radius of the tracers and returns large voids, about half of which are real. In a similar fashion, we complement these three-dimensional voids with a tomographic catalog of two-dimensional voids. The second definition is the spherical void finder of \citet{Padilla2005}, as extended by \citet{Ruiz2015,Ruiz2019}, which we ran on the same quasars; this sample of voids built with the Sparkling code contains many more, smaller voids and classifies each one by its environment into void-in-void (R-type) and void-in-cloud (S-type) objects \citep{Sheth2004,Ceccarelli2013}. Small voids embedded in overdense compensation walls are expected to be overcompensated and to produce a positive convergence, which makes the second catalog a test of the void profile rather than of the void deficit alone. In both cases, we calibrate the shot-noise contamination with the official DESI random catalogs, test the stacking code with eight DR1 quasar mocks, and derive the covariance from simulated CMB-lensing reconstructions.

We proceed in the following order. Section~\ref{sec:data} presents the DESI DR1 quasars, their random catalogs and mocks, the Planck PR4 and ACT DR6 lensing maps, and the AbacusSummit proxy that provides the $\Lambda$CDM expectation. Section~\ref{sec:finders} describes the two void finders, the choice of the density threshold for a sparse tracer, and the tomographic two-dimensional voids, and Sec.~\ref{sec:catalogs} measures how many of the voids are real by applying the finders to the random catalogs and to the mocks. Section~\ref{sec:method} explains how the convergence is stacked, how the control voids cancel the fluctuations of the map on scales larger than the voids, and how the templates, the filter, and the covariance are built. Section~\ref{sec:popcorn} gives the main result, the lensing of the Popcorn and tomographic voids on PR4 and ACT, with the matter profile reconstructed from it, the role of the tracer density and luminosity, and the systematic tests. Section~\ref{sec:sparkling} shows that the smaller Sparkling voids produce a positive convergence, splits them by environment and size, and compares them with the Popcorn voids, and Sec.~\ref{sec:varydth} repeats the analysis with two other thresholds. Section~\ref{sec:discussion} compares our amplitudes with previous detections of void lensing and turns them into a constraint on $S_8$ at $z\simeq1.5$, and Sec.~\ref{sec:conclusions} summarizes the results. We adopt the DESI fiducial flat $\Lambda$CDM cosmology, with $\Omega_{\rm m}=0.3152$, $h=0.6736$, and one massive neutrino of 0.06\,eV, and quote comoving distances in $\hMpc$.

\section{Quasars, lensing maps, and simulation}\label{sec:data}

\label{sec:desi}%

Quasars are accreting supermassive black holes hosted by massive halos, so they trace the matter field with a large bias but at a low number density. DESI quasars (QSOs) are selected from the Legacy Imaging Surveys with optical and WISE colors \citep{DESI2016,DESI2022,Chaussidon2023}. We use the DR1 large-scale structure (LSS) clustering catalogs, version 1.5\footnote{\url{https://data.desi.lbl.gov/public/dr1/survey/catalogs/dr1/LSS/iron/LSScats/v1.5/}} \citep{Ross2025,DESI2024II,DESI2025}, which provide the quasars of both Galactic caps with their redshifts and weights, the corresponding random catalogs (about 15 randoms per quasar in each of several realizations), and a Hierarchical Equal Area isoLatitude Pixelization (HEALPix)\footnote{\url{https://healpix.sourceforge.io}} \citep{Gorski2005} mask at $N_{\rm side}=256$. With $1<z<2$ the sample contains 706\,723 quasars, 458\,790 in the northern Galactic cap (NGC) and 247\,933 in the southern one (SGC). The footprint covers 9548\,deg$^2$, of which 7198\,deg$^2$ are observed once the masked fraction of each pixel is taken into account, and the comoving volume of the survey is $32.8\,h^{-3}$Gpc$^3$. The weights correct for imaging systematics, redshift failures, and fiber assignment, and the randoms follow the angular mask and the radial selection $n(z)$ of the data. At $z=1.53$, the mean redshift of our quasars, the bias is $b_{\rm QSO}=2.35$ \citep{Laurent2017}.

To test the full analysis we use eight DR1 quasar mocks built on the AbacusSummit simulations \citep{Maksimova2021}. Five are the version 4.2 mocks, one with the DR1 fiber assignment and four complete, and three are the mocks with alternative merged target ledgers (MTL), which reproduce the full fiber-assignment history of DR1 \citep{Lasker2025}. Each mock is cut to $1<z<2$ and processed as the data.

\label{sec:maps}%

Our baseline map is the Planck PR4 minimum-variance reconstruction\footnote{\url{https://github.com/carronj/planck_PR4_lensing}} \citep{Carron2022}, which improves the signal-to-noise of the Planck 2018 map \citep{Planck2018lens} by almost 20 percent. We subtract the mean field, keep $8\le L\le2048$, and apply the Wiener filter of Eq.~(\ref{eq:wiener}), built from the fiducial convergence spectrum $C_L^{\rm fid}$ computed with the Code for Anisotropies in the Microwave Background (CAMB)\footnote{\url{https://camb.info}} \citep{Lewis2000} and $N_L$ is an independent empirical estimate of the reconstruction noise of PR4. This filter agrees with one built from $N_L=C_L^{\rm obs}-C_L^{\rm fid}$ to better than one percent at $L\gtrsim30$; since the voids subtend about one degree ($L\simeq200$), the stacks are almost identical with the two filters. We also use the Planck 2018 minimum-variance map\footnote{\url{https://pla.esac.esa.int}} as a check.

The second map is the ACT DR6 baseline reconstruction\footnote{\url{https://lambda.gsfc.nasa.gov/product/act/}} \citep{Qu2024,Madhavacheril2024,MacCrann2024}, with $40\le L\le2048$ and the same type of Wiener filter. ACT covers 6301 of the 15\,692 Sparkling voids and 500 of the 1176 Popcorn voids that fall in the PR4 mask, and its noise is independent of Planck. ACT DR6 also provides 400 simulated reconstructions of the baseline and of the curl estimator, which contains no lensing and is used as a null test. All maps are handled with healpy\footnote{\url{https://healpy.readthedocs.io}} \citep{Zonca2019}.

\label{sec:box}%

To predict the matter profile of voids selected like ours, we use the halos of the AbacusSummit\footnote{\url{https://abacussummit.readthedocs.io}} simulations \citep{Maksimova2021} at $z=0.8$. In a slab of $475\times2000\times2000\,h^{-3}$Mpc$^3$ we select halos that match the DR1 quasars in number density ($2.49\times10^{-5}\,h^3$Mpc$^{-3}$) and in the product of bias and growth factor at $z=1.52$, and rescale the matter field to that redshift. The slab is embedded in a periodic box with a Poisson buffer, and each void finder is run on it with the same parameters as on the data, with the minimum radius scaled by the mean tracer separation. The matter density around the box voids is measured on a grid of $12.5\hMpc$ cells. This proxy is in real space, at a single snapshot, and contains a few hundred Popcorn voids, so its prediction carries an uncertainty of 10--15 percent.

\section{Finding voids in a sparse tracer}\label{sec:finders}

A void is a region where the matter density is below the mean, but a survey only shows where the tracers are missing. The two are related through the bias of the tracers and through the Poisson noise of their counts. With a mean separation of about $37\hMpc$, a sphere of $40\hMpc$ holds only a few quasars on average, so empty spheres of this size appear even in a random distribution of points. The two finders described below deal with this noise in different ways: Popcorn keeps only large voids above a radius set by the shot noise, while Sparkling keeps all spheres and records the environment in which each one lies.

\subsection{Popcorn: unions of underdense spheres}\label{sec:popfinder}

A popcorn void is a free-form underdense region defined as the union of spheres whose joint integrated density contrast stays below a threshold $\Dth$ \citep{Paz2023}. The definition is inspired by the excursion-set theory: the same threshold that selects a void also sets its boundary, and the removal of overlapping voids and of objects below the shot-noise scale is part of the algorithm. We use the rewrite of the code\footnote{\url{https://gitlab.com/void-research-labs/popcorn-void-finder}} by \citet{Schachner2026}, which supersedes the original implementation of \citet{Paz2023}, makes runs reproducible through a fixed seed for the random recentering, and introduces an objective criterion for the minimum radius. The finder runs in three stages.

All stages use the same quantity. For a region $W$ of volume $V_W$ that contains $N_W$ tracers, the integrated density contrast, and that of a sphere of radius $R$ centered at $\boldsymbol{x}$, are
\begin{equation}
\Delta_W=\frac{N_W}{n_0\,V_W}-1,\qquad
\Delta(\boldsymbol{x},R)=\frac{3\,N(<R\,|\,\boldsymbol{x})}{4\pi n_0R^3}-1,
\label{eq:dth}
\end{equation}
where $N(<R\,|\,\boldsymbol{x})$ is the number of tracers within a distance $R$ of $\boldsymbol{x}$ and $n_0$ is the mean density of the tracers. A region is accepted as (part of) a void when $\Delta_W\le\Dth$. The threshold is a condition on the mean density inside the whole region, not on the density at its edge: with $\Dth=-0.7$ the void must contain at most 30 percent of the tracers expected for its volume. Because the tracer sample is homogenized to a constant density before the run (see below), each quasar counts once, with no weights, and $n_0$ is the same at all redshifts, so the same $\Dth$ selects voids of the same tracer contrast across $1<z<2$. In the excursion-set picture, $\Dth$ plays the role of the shell-crossing barrier of the linear matter contrast, $\delta_v\simeq-2.81$, which corresponds to a nonlinear matter contrast of $-0.8$ \citep{Sheth2004}. For tracers with linear bias $b$ the equivalent matter contrast is roughly $\Dth/b$, so $\Dth=-0.7$ with $b_{\rm QSO}=2.35$ selects regions with a mean matter contrast of about $-0.3$, shallower than the shell-crossing value.

First, a spherical finder grows around every cell of a grid the largest sphere with integrated contrast below $\Dth$, recenters it by random displacements that increase its radius, and removes overlaps, keeping the larger sphere. Second, each surviving sphere is the root of a popcorn void, to which the code adds, one at a time, the sphere centered on its surface that adds the largest volume while the integrated contrast of the union stays below $\Dth$. Third, when two popcorn voids overlap by more than a sphere of the minimum radius, the one with the larger root is kept. A popcorn void is the union $U=\bigcup_{k=1}^{n}B_k$ of $n$ member spheres $B_k$ with centers $\boldsymbol{c}_k$ and radii $r_k$, where $B_1$ is the root sphere. Its volume and integrated contrast are
\begin{equation}
V=\int{\rm d}^3x\;\mathcal{I}_U(\boldsymbol{x}),\qquad
\Delta=\frac{N_U}{n_0V}-1\le\Dth,
\label{eq:vunion}
\end{equation}
where $\mathcal{I}_U$ is one inside $U$ and zero outside, $N_U$ is the number of quasars in $U$, and $n_0$ is the mean density of the homogenized sample (see below). The finder accumulates $V=\sum_k\Delta V_k$, where $\Delta V_k$ is the volume that sphere $k$ adds outside the spheres $B_1,\dots,B_{k-1}$ already in the void. The size of the void is its effective radius, the radius of the sphere with the same volume,
\begin{equation}
\Reff=\left(\frac{3V}{4\pi}\right)^{1/3},
\label{eq:reff}
\end{equation}
so that $\Reff=r_1$ for a single sphere and $\Reff>r_1$ when the void has more than one member. The center of the void is the volume-weighted barycenter of the union,
\begin{equation}
\boldsymbol{x}_v=\frac{1}{V}\int_U{\rm d}^3x\;\boldsymbol{x},
\label{eq:inertia}
\end{equation}
evaluated with 3000 points distributed uniformly in $U$, counting overlaps once.\footnote{In both finders the center is that of the largest sphere that satisfies the threshold, refined by random displacements that are accepted only if they increase the radius; since almost all Popcorn voids are single spheres, the barycenter coincides with that center. With about 17 quasars in a sphere of $59\hMpc$, the center is uncertain by a fraction of the mean separation; this miscentering makes the stacked profile shallower and wider, but it does not bias $A$, because the templates are measured around centers found in the same way: the quasar profile around the same voids for Popcorn, and the matter profile around the voids of the box proxy for Sparkling.} The redshift $z_v$ of the void is that of $\boldsymbol{x}_v$, and its angular radius is $\theta_v=\Reff/\chi(z_v)$.

The minimum radius is the main parameter for a sparse tracer. In a Poisson distribution with density $n_0$, a sphere of radius $R$ contains on average $\lambda(R)=4\pi n_0R^3/3$ points, and the probability that it satisfies the void condition of Eq.~(\ref{eq:dth}) by chance is
\begin{equation}
P_{\rm P}(R)=\sum_{N=0}^{\lfloor(1+\Dth)\lambda\rfloor}\frac{\lambda^N e^{-\lambda}}{N!} .
\label{eq:ppois}
\end{equation}
For the homogenized quasars and $\Dth=-0.7$, $\lambda=17$ at $R=59\hMpc$, and $P_{\rm P}$ falls from $3\times10^{-2}$ at $R=40\hMpc$ to $5\times10^{-4}$ at $59\hMpc$ and $5\times10^{-6}$ at $70\hMpc$. Below a certain scale, the void size function (VSF) is dominated by these shot-noise voids, whereas at large radii it follows the Schechter-like shape of real voids \citep{Schachner2026}. Following that work, we run the spherical stage with a small provisional minimum radius and describe the size function of the spherical voids as a power law at small radii joined to a Schechter function at large radii,
\begin{equation}
\frac{{\rm d}n}{{\rm d}\log R}=
\begin{cases}
b\,R^{a}, & R<\Rshot,\\[1mm]
\phi^*\left(\dfrac{R}{R^*}\right)^{\alpha}e^{-R/R^*}, & R\ge\Rshot,
\end{cases}
\label{eq:vsfmodel}
\end{equation}
where the shot-noise radius $\Rshot$ separates the two regimes. The power law describes the Poisson voids and has no physical meaning beyond this range. We require the two branches to meet at $\Rshot$, which leaves five parameters. The measured VSF is $\hat y_k=N_k/(V_{\rm s}\,\Delta\log R_k)$, with $N_k$ spherical voids in logarithmic bin $k$ and $V_{\rm s}$ the volume of the footprint between $z=1$ and 2. For each candidate cut $R_c$ we fit the other four parameters to $\log\hat y_k$ with Poisson errors, and the shot-noise radius is the cut with the lowest $\chi^2$, which becomes the minimum radius of the popcorn stage,
\begin{equation}
\Rshot=\underset{R_c}{\arg\min}\;\chi^2(R_c),\qquad R_{\rm min}=\Rshot .
\label{eq:rshot}
\end{equation}
The size function of popcorn voids starts at $\Rshot$ by construction. For the DR1 quasars we use the 2434 spherical voids with at least 90 percent of their volume inside the footprint, in 20 logarithmic bins between the smallest and the largest radius, and scan the cuts between the third and the fourth-to-last bin; the minimum is at $\Rshot=59.1\hMpc$, with a slope $a\simeq-1.6$ below it. Since $\lambda\propto n_0R^3$, the shot-noise radius scales as $n_0^{-1/3}$, that is, with the mean separation of the tracers, here $\Rshot\simeq1.6$ mean separations. The only change we made to the code is an optional mask of seed cells, so that seeds are searched only in cells that touch the footprint; voids centered outside the footprint are discarded anyway.

Popcorn works on periodic boxes of uniform density. We therefore keep each quasar with probability $n_0\,w_{\rm sys}w_{\rm zfail}/n(z)$, which leaves 498\,368 quasars with a uniform density $n_0=2.01\times10^{-5}\,h^3$Mpc$^{-3}$ and a mean separation of $37\hMpc$, and we place the survey at the center of a box of side $7960\hMpc$ whose remaining volume, together with the masked fraction of each pixel, is filled with Poisson particles of the same density. Voids with at least 90 percent of their volume inside the footprint are kept. The 208\,355 quasars removed by the homogenization are not used by the finder and serve in Sec.~\ref{sec:catalogs} as an independent test. We adopt $\Dth=-0.7$, for which the data give $\Rshot=59.1\hMpc$, stable to better than $1\hMpc$ against the binning; Sec.~\ref{sec:dth} explains this choice.

\label{sec:dth}%

For galaxies, spherical finders usually adopt $\Dth=-0.9$ \citep{Padilla2005,Ceccarelli2013,Ruiz2015}, motivated by the excursion-set picture: a spherical underdensity reaches shell crossing when its nonlinear matter contrast is about $-0.8$ \citep{Sheth2004,Jennings2013}, and for galaxies with a bias of one to two a tracer contrast of $-0.9$ is close to this value. For quasars this correspondence breaks down. With $b_{\rm QSO}\simeq2.35$, even a region empty of quasars corresponds to $\delta_m\simeq-1/b\simeq-0.43$, so no tracer threshold reaches shell crossing, and Table~\ref{tab:dth} shows that the thresholds between $-0.5$ and $-0.9$ select matter contrasts between $-0.21$ and $-0.38$. The threshold must instead balance the depth of the selected regions against the shot noise of a sparse tracer.

\begin{table}
\caption{Effect of the threshold on the shot-noise voids of the homogenized quasar sample.}
\label{tab:dth}
\centering\small\setlength{\tabcolsep}{4pt}
\begin{tabular}{cccccc}
\toprule
$\Dth$ & $\Dth/b_{\rm QSO}$ & $N_{\rm max}$ & $P_{\rm P}(59\hMpc)$ & $R_{\rm P}$ [$h^{-1}$Mpc] & $P_{\rm v}$ \\
\midrule
$-0.5$ & $-0.21$ & 8 & $1.1\times10^{-2}$ & 74 & 0.52 \\
$-0.6$ & $-0.26$ & 6 & $1.7\times10^{-3}$ & 64 & 0.31 \\
$-0.7$ & $-0.30$ & 5 & $5.6\times10^{-4}$ & 57 & 0.13 \\
$-0.8$ & $-0.34$ & 3 & $3.3\times10^{-5}$ & 52 & 0.02 \\
$-0.9$ & $-0.38$ & 1 & $5.8\times10^{-7}$ & 45 & 0.002 \\
\bottomrule
\end{tabular}
\tablefoot{$N_{\rm max}$ is the largest number of quasars allowed in a sphere of $59\hMpc$, which contains $\lambda=17$ on average; $P_{\rm P}$ is the probability that such a sphere is a void by chance (Eq.~\ref{eq:ppois}); $R_{\rm P}$ is the radius at which $P_{\rm P}$ falls to $5\times10^{-4}$; and $P_{\rm v}$ is the probability that a sphere of the same radius around a typical real void, with a mean tracer contrast of $-0.5$, passes the threshold.}
\end{table}

A sphere of radius $59\hMpc$ contains on average 17 homogenized quasars. With $\Dth=-0.7$ it is accepted when it contains at most five, which happens by chance with a probability of $5.6\times10^{-4}$ (Eq.~\ref{eq:ppois}). For a shallower threshold the Poisson voids grow quickly: with $\Dth=-0.6$ six quasars are allowed and the chance probability is three times larger, and with $\Dth=-0.5$ it is twenty times larger. For a deeper threshold the real voids disappear instead. A real void of this size has a mean tracer contrast of about $-0.5$ (the matter contrast of $-0.2$ of the box voids times the quasar bias), so it is expected to contain about eight quasars, and it passes the threshold only if its count fluctuates down to the allowed value. This happens with a probability $P_{\rm v}$ of 0.13 for $\Dth=-0.7$, but only 0.02 for $-0.8$ and 0.002 for $-0.9$ (Table~\ref{tab:dth}). A deep threshold thus gives a pure catalog with very few voids, and a shallow one a large catalog dominated by noise.

The threshold also sets the minimum void size: the radius $R_{\rm P}$ at which the chance probability falls to $5\times10^{-4}$ is $57\hMpc$ for $\Dth=-0.7$, close to the shot-noise radius $\Rshot=59.1\hMpc$ that the fit finds independently in the data.

We checked the shallow side directly. With $\Dth=-0.5$, Popcorn finds 2543 voids in the data and 2518 in a Poisson catalog with the same density, footprint, and buffer: the data contain no measurable excess, and the shot-noise radius of the fit, $60\hMpc$, no longer separates noise from real voids because the size function of the noise extends beyond it. With $\Dth=-0.7$ the data give 1245 voids against $662\pm35$ in the three DESI random realizations, an excess of 583 real voids and a purity of 0.47 (Sec.~\ref{sec:purity}). This is the shallowest threshold at which the data separate clearly from the randoms, and the deepest at which several hundred real voids remain. The threshold of the Sparkling sample was set to the same value, so that both finders select the same tracer contrast.

The choice of $\Dth$ does not bias the lensing amplitude, since the box proxy and the controls are run with the same threshold and minimum radius; Sec.~\ref{sec:varydth} tests this with full runs at $\Dth=-0.6$ and $-0.8$.

\subsection{Voids in projected slices}\label{sec:2d}

In a sparse sample, three-dimensional voids are short in the radial direction. A complementary approach, common in photometric surveys \citep{Vielzeuf2021,Kovacs2022}, is to find voids in projected slices, which average the matter density over a longer radial path. We divide the comoving range $\chi(z=1)\le\chi<\chi(z=2)$ into $N_{\rm sl}=6$ slices of equal depth,
\begin{equation}
\chi_s=\chi(1)+s\,D,\qquad D=\frac{\chi(2)-\chi(1)}{N_{\rm sl}}=215\hMpc,
\label{eq:slices}
\end{equation}
with $s=0,\dots,5$, and in each slice compute the projected quasar density contrast on a HEALPix grid with $N_{\rm side}=128$,
\begin{equation}
\delta_{\rm 2D}(\hat{\boldsymbol n})=\frac{N_{\rm q}(\hat{\boldsymbol n})}{\alpha_s\,N_{\rm r}(\hat{\boldsymbol n})}-1,\qquad
\alpha_s=\frac{\sum_{\hat{\boldsymbol n}}N_{\rm q}}{\sum_{\hat{\boldsymbol n}}N_{\rm r}},
\label{eq:delta2d}
\end{equation}
where $N_{\rm q}$ and $N_{\rm r}$ are the weighted numbers of quasars and randoms of the slice in the pixel, so that the radial selection cancels in the ratio. Unlike the three-dimensional finder, this one uses all the quasars with their weights, without homogenization. The map is smoothed with a Gaussian of comoving width $\sigma=20\hMpc$, that is, an angular width $\sigma/\bar\chi_s$ at the central distance $\bar\chi_s$ of the slice, normalized by the smoothed mask to avoid edge effects. Local minima of the smoothed map with $\delta_{\rm 2D}<-0.3$ are the seeds. Around each seed, from the deepest one, we compute the integrated projected contrast of the unsmoothed map in a disk of comoving radius $R$,
\begin{equation}
\Delta_{\rm 2D}(<R)=\frac{\sum_{\vartheta_p<R/\bar\chi_s}N_{\rm q}(\hat{\boldsymbol n}_p)}{\alpha_s\sum_{\vartheta_p<R/\bar\chi_s}N_{\rm r}(\hat{\boldsymbol n}_p)}-1,
\label{eq:Delta2d}
\end{equation}
where $\vartheta_p$ is the angle between pixel $p$ and the seed, and grow $R$ until $\Delta_{\rm 2D}$ reaches $-0.3$. We retain voids with $R\ge40\hMpc$, at least 90 percent of its disk is unmasked, and if its center is outside every deeper void already accepted. Equation~(\ref{eq:Delta2d}) is the projected analog of Eq.~(\ref{eq:dth}): a three-dimensional void selects a sphere of volume $4\pi R^3/3$, whereas a two-dimensional void selects a cylinder of radius $R$ and length $D$, of volume $\pi R^2D$, which for $R=40\hMpc$ is four times larger. If the underdensity is shorter than the slice, the projected contrast is diluted by the empty part of the cylinder,
\begin{equation}
\delta_{\rm 2D}(x)=\frac{1}{D}\int_{-D/2}^{D/2}{\rm d}l\;\delta\!\left(\sqrt{R^2x^2+l^2}\right)\simeq\frac{R}{D}\,\Sigma(x),
\label{eq:dilution}
\end{equation}
with $\Sigma$ the projected profile of Eq.~(\ref{eq:sigma}). This is why the two-dimensional threshold, $-0.3$, is shallower than the three-dimensional one, $-0.7$, and why the two finders respond to different structures: the three-dimensional finder selects compact underdensities, whereas the two-dimensional finder can also select underdensities elongated along the line of sight or several smaller ones aligned within one slice. This gives 1825 two-dimensional voids, 1732 of them in the PR4 mask. Only 34 percent of their centers fall inside a three-dimensional Popcorn void, so the two catalogs sample largely different structures.

\subsection{Sparkling: spheres and their environment}\label{sec:sparkfinder}

The second void sample is built with Sparkling\footnote{\url{https://gitlab.com/andresruiz/Sparkling}}, a spherical void finder for numerical simulations and galaxy surveys that identifies non-overlapping underdense spheres with a fixed integrated density contrast set by the user. The code is an extended version of the spherical finder of \citet{Padilla2005} presented and used by \citet{Ruiz2015,Ruiz2019}. Seeds are placed at the underdense cells of a Voronoi tessellation of the tracers; around each one the integrated contrast $\Delta(r)$ is computed in growing spheres until it exceeds the threshold, here $\Delta=-0.7$; random displacements of the center are accepted when they enlarge the sphere, which centers the void; and overlapping spheres are rejected, starting from the largest. The survey version of the code works with the angular mask and the radial selection of the sample. We ran Sparkling on the DR1 quasars at $1<z<2$, with the clustering-catalog weights and no further cuts, using the redshift-space positions, $\Omega_{\rm m}=0.3138$ for the distance conversion, and an integrated density threshold $\Delta(<R)\le-0.7$. Voids whose sphere crosses the survey boundary are discarded. The resulting sample contains 16\,557 non-overlapping voids, 10\,995 in the NGC and 5562 in the SGC, with radii from 24 to $84\hMpc$ and a median of $40\hMpc$. For each void the catalog provides the integrated contrast at $R$ and the maximum of the integrated contrast between $2R$ and $3R$,
\begin{equation}
\Delta_{\rm env}=\max_{2R\le r\le3R}\Delta(<r),\qquad
\begin{cases}\Delta_{\rm env}<0: & \text{R-type},\\ \Delta_{\rm env}>0: & \text{S-type},\end{cases}
\label{eq:rs}
\end{equation}
which defines its large-scale environment: R-type voids (void-in-void) lie in large-scale underdense regions, whereas S-type voids (void-in-cloud) are surrounded by an overdense shell and lie in large-scale overdense regions \citep{Sheth2004,Ceccarelli2013}. The sample contains 3150 R-type and 13\,407 S-type voids. A completeness flag measures how well each void is sampled near the survey edges: flag $=2$ means that the sphere of radius $2R$ lies entirely inside the survey, and $1<{\rm flag}<2$ that the void is complete within $R$ but not within $2R$; 10\,721 voids have flag $=2$.

To build controls and mock catalogs for this definition we wrote a fast implementation of the same criterion, based on a $k$-d tree, with seeds on a $10\hMpc$ grid, the same threshold and minimum radius, an overlap removal that keeps the largest voids first, and a random-walk recentering. On the DR1 quasars it returns 11\,782 voids with a size distribution similar to the Sparkling one, and on each DESI random realization about 13\,000.

\section{Real and spurious voids}\label{sec:catalogs}

A Poisson process produces empty regions by chance, so the catalog of a sparse tracer mixes underdensities of the matter field with fluctuations of the counts, and only the first lens the CMB at full strength. The Popcorn run with $\Dth=-0.7$ returns 1245 voids, 768 in the NGC and 477 in the SGC, with effective radii $\Reff$ between 59 and $93\hMpc$, a median of $62.5\hMpc$, and a mean redshift of 1.53. They fill 4 percent of the volume. Almost all are single spheres, with 1.05 member spheres on average: at this threshold the algorithm rarely finds an additional member sphere above $\Rshot$ that keeps the union below $\Dth$. A new member must itself be almost empty, and a sphere of $59\hMpc$ centered on the edge of a void reaches into the surrounding wall, where the quasar density is near or above the mean, so it raises the integrated contrast of the union above the threshold. Spheres without a popcorn counterpart are below $\Rshot$, outside the footprint cut, or removed by the overlap criterion.

\label{sec:purity}%

For a sparse tracer the central issue is the fraction of these voids that are real. We measure it by running the full analysis, with the same box, buffer, threshold, and minimum radius, on three realizations of the DESI randoms, each thinned with weight $1/n(z)$ to the number of homogenized quasars in each cap. The randoms have the exact footprint, masked regions, and radial selection of the data but no structure, so every void found in them is a shot-noise void. They contain 689, 623, and 674 voids, $662\pm35$ on average, and a pure Poisson box with the same number of points gives 658. All the size functions and purities are built from the counts of voids, $N(\ge R)$ above a radius cut and $N_k$ in a bin $k$ of $\Reff$, in the data and in each random realization $c=1,\dots,N_{\rm r}$, with $N_{\rm r}=3$. The size functions are these counts divided by the volume $V_{\rm s}$ of the footprint between $z=1$ and 2, the number of voids beyond shot noise is $N_{\rm exc}=N_{\rm QSO}-\langle N_{\rm rand}\rangle$, with $\langle\cdot\rangle$ the mean over the random realizations and the error from their scatter, and the purity above a cut and in a bin are
\begin{gather}
p(\ge R)=1-\frac{\langle N_{\rm rand}(\ge R)\rangle}{N_{\rm QSO}(\ge R)},\nonumber\\
p_k=\max\left[0,\;1-\frac{\langle N_{{\rm rand},k}\rangle}{N_{{\rm QSO},k}}\right],
\label{eq:purity}
\end{gather}
with errors from the scatter among the realizations. A void of radius $\Reff$ in bin $k$ has purity $p(\Reff)=p_k$. For the full catalog, $N_{\rm exc}=583\pm35$, a global purity of 47 percent.

\begin{figure}\centering
\includegraphics[width=\columnwidth]{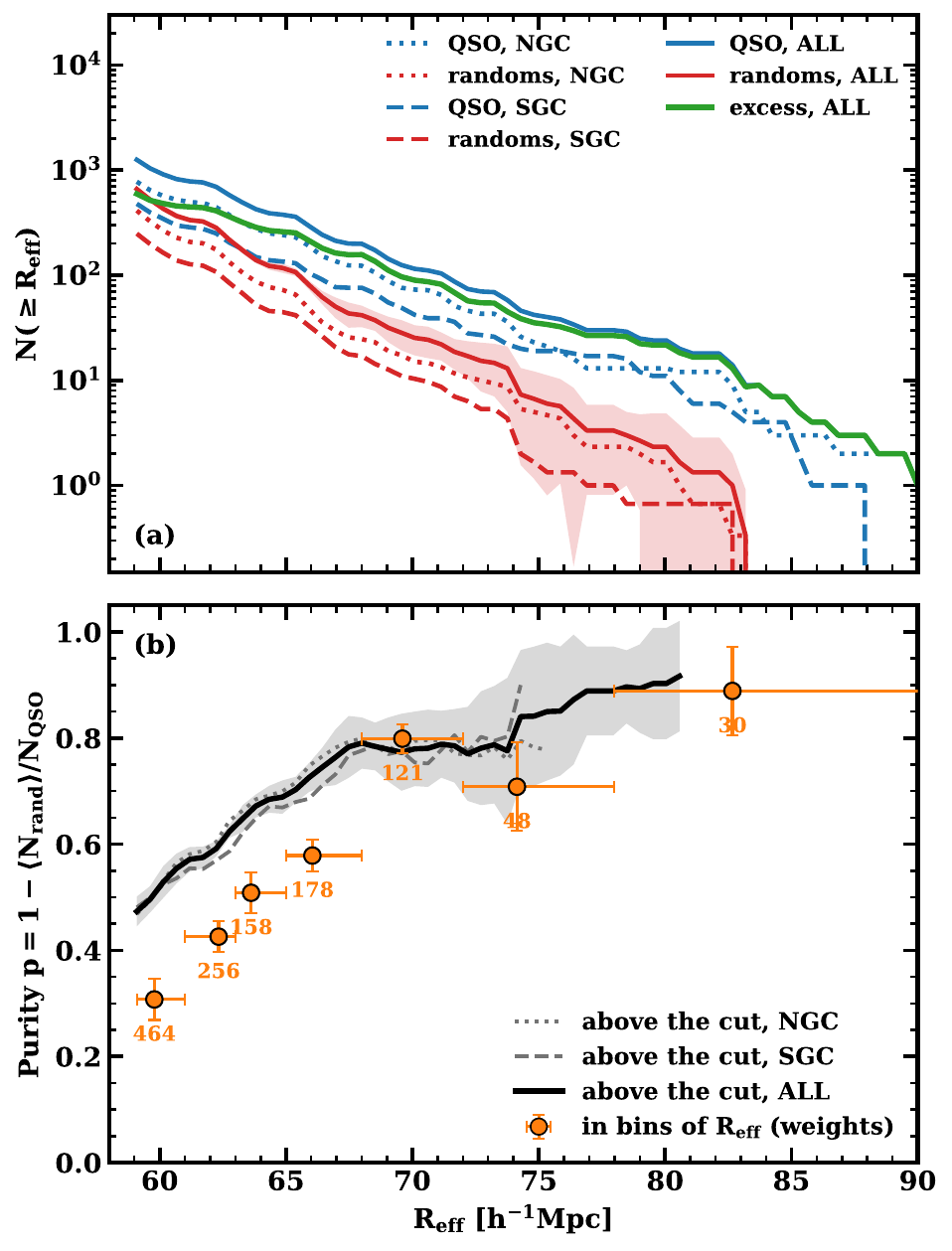}
\caption{Popcorn voids in the data and in the DESI random controls. (a) Cumulative number of voids above a radius cut in each cap and in total, for the data (blue), the randoms (red, mean and scatter of three realizations), and their difference (green). (b) Purity, $p=1-\langle N_{\rm rand}\rangle/N_{\rm QSO}$, of the voids above a radius cut, for both caps (black line, with the scatter of the three random sets as a band) and for each cap (gray lines), shown only where at least 20 data voids remain above the cut. The orange points give the purity in the seven bins of $\Reff$ used as weights in the stack, placed at the mean radius of the voids in each bin; the horizontal bars span the bin, and the numbers give the data voids in it.}
\label{fig:purity}
\end{figure}

The contamination is concentrated at small radii (Fig.~\ref{fig:purity}). The radii of the data voids extend to $93\hMpc$ with a median of $62.5\hMpc$, and the data have a longer tail toward large radii than the random controls and the Poisson box, whose size functions fall more steeply above $\Rshot$. Between 59 and $61\hMpc$ the controls contain 70 percent as many voids as the data, whereas above $64\hMpc$ the purity is 67 percent (397 voids, 266 in excess) and above $68\hMpc$ it is 79 percent (197 voids, 156 in excess). The break of the size function at $\Rshot$ is present with the same position in the randoms and in the Poisson box, which contain no real voids at all. This is expected, since the break comes from the Poisson probability of Eq.~(\ref{eq:ppois}), which depends only on the mean number of tracers $\lambda\propto n_0R^3$ and is the same for any sample with the density of the data. At the density of the DR1 quasars, the $\Rshot$ criterion marks the change of regime of the size function but does not by itself separate real from spurious voids; this separation requires the random calibration. In the lensing analysis we use this calibration in two ways: we subtract the stack on the random-catalog voids from the data stack, and we weight each void by the purity of its radius bin.

The quasars removed by the homogenization provide an independent check. A shot-noise underdensity in the retained quasars does not correspond to an underdensity in the removed ones, yet their density inside $0.8\,\Reff$ of the void centers is $\rho_{\rm rem}=0.742\pm0.012$ of the mean. If shot-noise voids have the mean density of the removed quasars and a fraction $p$ of the voids is real, $\rho_{\rm rem}=p\,(1+\delta_{\rm real})+(1-p)$, so
\begin{equation}
\delta_{\rm real}=\frac{\rho_{\rm rem}-1}{p},
\label{eq:rem}
\end{equation}
which gives $\delta_{\rm real}\simeq-0.55$ for $p=0.47$, consistent with genuine underdensities of this size.

\label{sec:mocks}%

\begin{figure*}\centering
\includegraphics[width=0.88\textwidth]{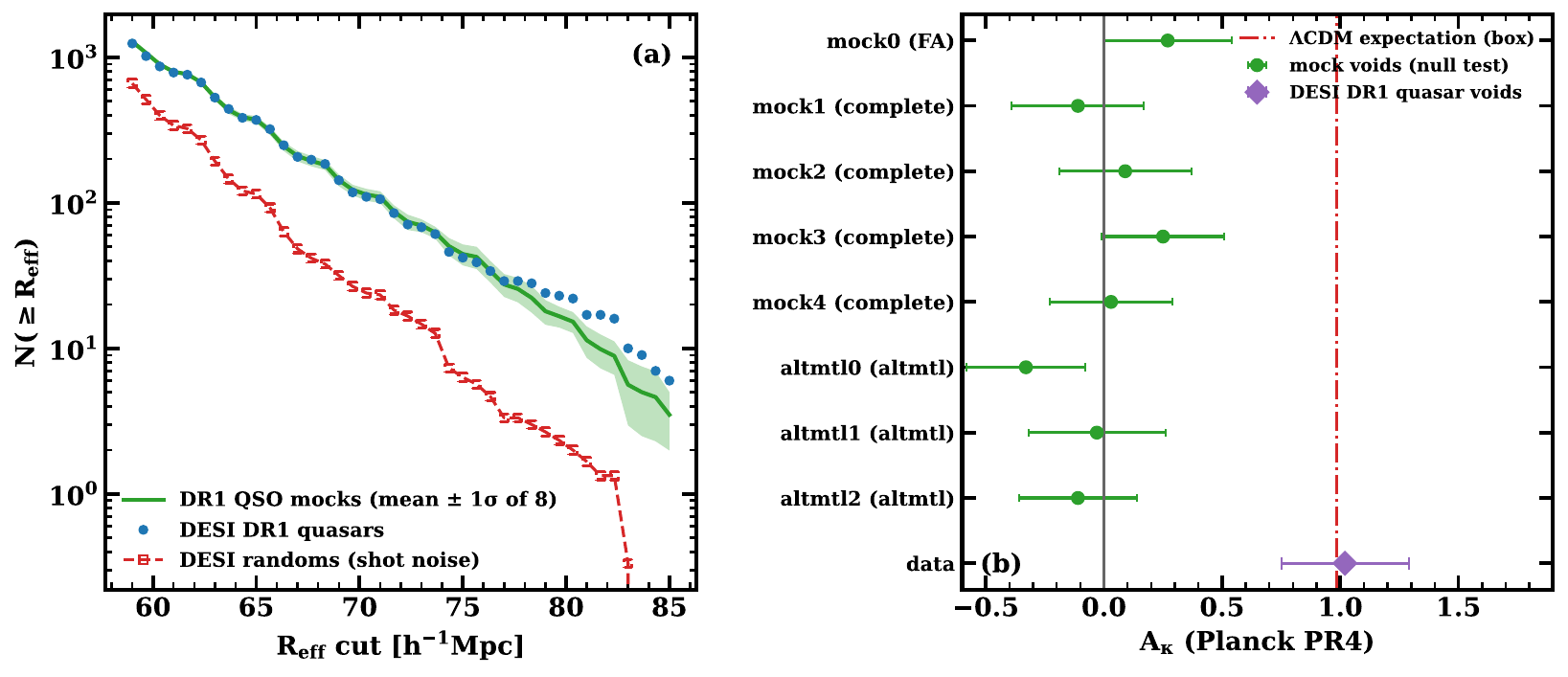}
\caption{Popcorn voids of the DR1 quasars against those of eight DR1 quasar mocks. (a) Cumulative number of voids above a radius cut in the data (blue), in the mocks (green, mean and $1\sigma$), and in the DESI randoms (red). (b) Lensing amplitude of the mock voids stacked on the real Planck PR4 map (a null test, green) and of the data voids (purple); the dash-dotted line is the $\Lambda$CDM expectation from the AbacusSummit proxy. All catalogs are Popcorn v2 voids with $1<z<2$ and $\Dth=-0.7$.}
\label{fig:mockcomp}
\end{figure*}

The eight mocks, homogenized to the data density with the same weights (about 499\,500 quasars each) and run with the same parameters, give $\Rshot$ between 58.9 and $62.6\hMpc$ and $1282\pm23$ voids, against 1245 in the data. Above $64\hMpc$ they contain $406\pm23$ voids (data: 397) and above $68\hMpc$ $192\pm15$ (data: 197). The cumulative counts of the data follow the mock band over the full range of radii (Fig.~\ref{fig:mockcomp}), with a mild excess of the largest voids ($\Reff>78\hMpc$). The void population of the DR1 quasars is the one predicted by $\Lambda$CDM quasar mocks, and in both cases about half of it is shot noise.

\label{sec:sparkpurity}%

\looseness=1 Our implementation of the spherical finder leads to the same conclusion for the smaller Sparkling voids, with an even lower purity. Running it with $\Delta<-0.7$ and $R\ge24\hMpc$ on the data and on the three random realizations, the randoms produce as many voids as the data at every radius below $55\hMpc$; only above about $60\hMpc$ do the data contain more. The purity in bins of $R$ relative to the mean separation is consistent with zero everywhere except in the last bin, and the mean purity of the Sparkling sample is about 4 percent. A Sparkling void of $40\hMpc$ is as likely to arise from Poisson fluctuations as from a real underdensity. This does not mean that its lensing signal vanishes. A tracer underdensity, real or produced by shot noise, lies on average in a region with slightly less matter, and its surroundings are on average denser. A purity weight would discard this information, so for the Sparkling voids we compare the data directly with voids found in the same way in the AbacusSummit proxy, whose matter profile includes the effect of shot noise.

\begin{figure}\centering
\includegraphics[width=\columnwidth,trim=0 0 466.7 0,clip]{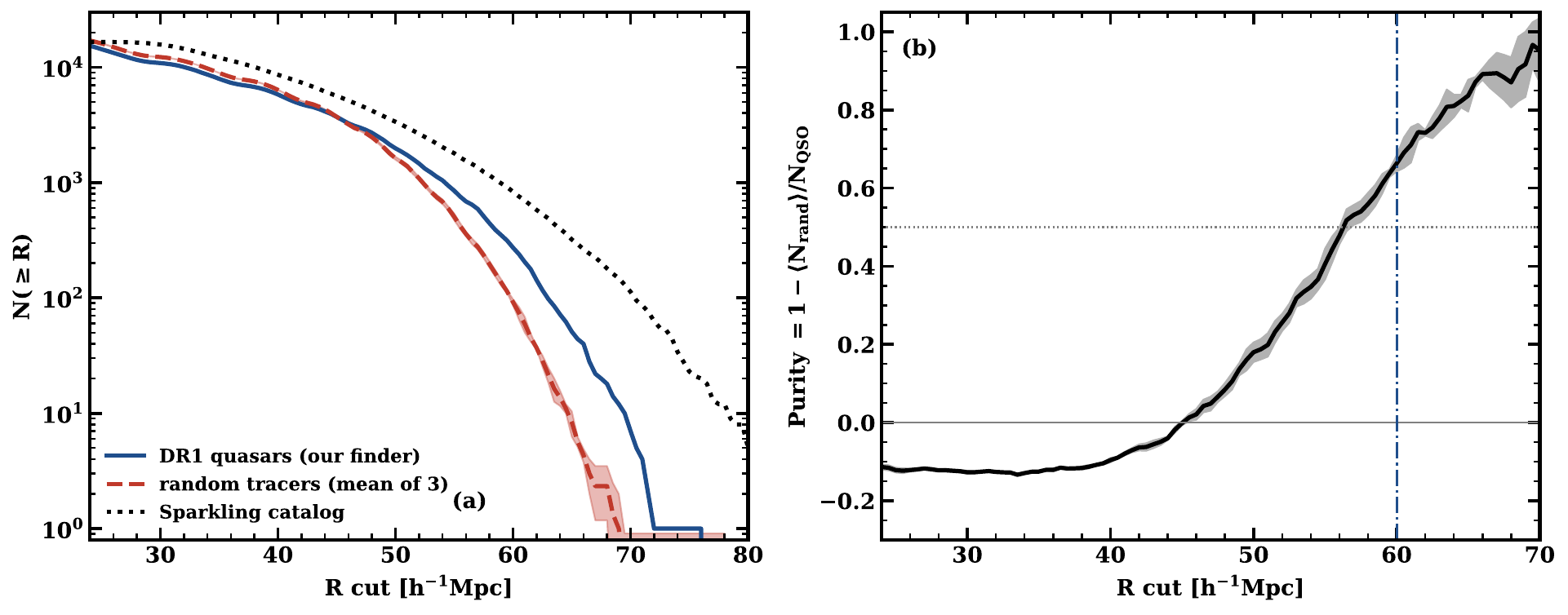}\\[1mm]
\includegraphics[width=\columnwidth,trim=455.0 0 0 0,clip]{e10_random_test.pdf}
\caption{Random-tracer test of spherical voids at the full density of the DR1 quasars. (a) Number of voids above a radius cut found by our implementation of the spherical finder in the quasars (blue) and in three random tracer catalogs with the same number of points, footprint, and $n(z)$ (red, mean and scatter), together with the Sparkling sample (dotted). (b) Purity above the radius cut, up to $70\hMpc$, beyond which only a handful of voids remain; the dash-dotted line marks the cut at $60\hMpc$ used in Sec.~\ref{sec:sparkR60}.}
\label{fig:randtest}
\end{figure}

\looseness=1 The homogenized tracers used above are sparser than the full sample on which the Sparkling sample was built, so we repeated the test at the full density, where the mean separation of the quasars is smaller and the voids are smaller as well. We built three random tracer catalogs, each with as many points as DR1 quasars in each cap (706\,723 in total), drawn from the official randoms and therefore with the footprint and radial distribution of the data but no structure, and ran our finder on them and on the full quasar sample, with a threshold that follows the measured mean density $\bar n(r)$ and a Poisson buffer outside the survey. The randoms produce 17\,083 voids and the data 15\,338 (Fig.~\ref{fig:randtest}). Below $45\hMpc$ the randoms contain 10--13 per cent more voids than the data, as expected if real structure merges several small underdensities into larger voids, and the purity, $1-N_{\rm rand}/N_{\rm QSO}$ above a radius cut, becomes positive only at $45\hMpc$. It reaches 0.18 at $50\hMpc$, 0.41 at $55\hMpc$, 0.66 at $60\hMpc$, and 0.84 at $65\hMpc$. Spherical voids traced by the DR1 quasars are individually reliable, with at least half of them real, only above about $57\hMpc$, which is close to the shot-noise radius of the Popcorn analysis. Our finder returns systematically smaller radii than the Sparkling code (medians of 35 and $40\hMpc$), so the radius at which the Sparkling sample becomes reliable is uncertain by about 10 per cent; running the Sparkling code itself on these random catalogs would remove this uncertainty.

\section{Measuring the convergence around voids}\label{sec:method}

\label{sec:profiles}%

A void removes mass from the lines of sight that cross it, and the CMB photons that pass through it are deflected away from its center. The convergence is therefore negative inside the void and turns positive where the lines of sight cross the compensation wall. Since the signal of one void is far below the noise of the maps, we average many voids after scaling each to its angular size. For each void $i$ with redshift $z_i$ and radius $R_i$ we compute the angular radius $\theta_{v,i}=R_i/\chi(z_i)$, with $\chi$ the comoving distance, and average the filtered convergence $\kappa^F$ (Sec.~\ref{sec:fit}) in 12 annuli of width $0.25\,\theta_{v,i}$ out to $3\theta_{v,i}$, using the unmasked pixels at $N_{\rm side}=512$ (1024 for the Popcorn analysis). With $x_{ip}=\theta_{ip}/\theta_{v,i}$ the scaled angular distance of pixel $p$ from the center of void $i$ and $m_p$ the mask, the profile in annulus $j$ is
\begin{gather}
\bar\kappa_{ij}=\frac{\sum_p m_p\,\kappa^F_p\,\mathcal{I}_j(x_{ip})}{\sum_p m_p\,\mathcal{I}_j(x_{ip})},\nonumber\\
\mathcal{I}_j(x)=\begin{cases}1, & 0.25\,(j-1)\le x<0.25\,j,\\ 0, & \text{otherwise,}\end{cases}
\label{eq:annulus}
\end{gather}
with $j=1,\dots,12$. A void is used for a given map only if at least 60 percent of the disk inside $\theta_{v,i}$ is unmasked. Because $\bar\kappa_{ij}$ is a linear function of the pixel values, all the profiles of a catalog can be written as one sparse matrix acting on the map. We define the assignment matrix $\mathsf{A}$, with one row for each pair of void $i$ and annulus $j$ and one column for each pixel $p$, whose element is $\mathcal{I}_j(\theta_{ip}/\theta_{v,i})$, with $\theta_{ip}$ the angle between pixel $p$ and the center of void $i$. With $\boldsymbol{\kappa}^F$ the vector of filtered pixel values and $\boldsymbol{m}$ the vector of mask values, Eq.~(\ref{eq:annulus}) becomes
\begin{equation}
P_{ij}\equiv\bar\kappa_{ij}=\frac{\sum_p\mathsf{A}_{(ij),p}\,m_p\,\kappa^F_p}{\sum_p\mathsf{A}_{(ij),p}\,m_p},\qquad\text{that is,}\qquad
\boldsymbol{P}=\frac{\mathsf{A}\,(\boldsymbol{m}\circ\boldsymbol{\kappa}^F)}{\mathsf{A}\,\boldsymbol{m}},
\label{eq:operator}
\end{equation}
where $\circ$ is the element-wise product and the division is element by element. $\mathsf{A}$ is sparse and depends only on the voids and the mask, so each new realization of the map requires only one sparse product. The stacked profile of a catalog is the weighted mean
\begin{equation}
K_j=\frac{\sum_i w_i\,\bar\kappa_{ij}}{\sum_i w_i},
\label{eq:stack}
\end{equation}
where $w_i=1$ for the unweighted stack and $w_i=p(R_i)$, the purity of the radius bin of the void (Sec.~\ref{sec:purity}), for the purity-weighted stack. Annuli with no unmasked pixels are left out of both sums.

Shot-noise voids produce little lensing, but they share the angular structure of the footprint with the real voids, and a stack on any catalog confined to the DR1 footprint contains fluctuations of the map and of its mask on scales much larger than a void. We remove these by subtracting, bin by bin, the stack on the control voids found in the DESI random catalogs with the same finder. The data vector of one catalog on one map is then
\begin{equation}
d_j=K_j-K^{\rm c}_j,
\label{eq:dvec}
\end{equation}
where $K^{\rm c}_j$ is Eq.~(\ref{eq:stack}) evaluated on the controls of all random realizations, with the same weighting scheme, $w_c=p(R_c)$, as the voids. A mode that is common to the voids and to the controls, such as a fluctuation of the map on the scale of the footprint or a residual of the mean field, cancels in Eq.~(\ref{eq:dvec}), while the lensing of the real voids does not. For the Sparkling voids the controls are the voids of our spherical finder in three random realizations (38\,946 in total).

\label{sec:templates}%

To compute the convergence of a void we use the Born approximation \citep{Bartelmann2001,Lewis2006}, in which the deflections are small and are integrated along the unperturbed path of the photons. The CMB convergence in the direction $\hat{\boldsymbol n}$ is then the projection of the matter density contrast along this path,
\begin{gather}
\kappa(\hat{\boldsymbol n})=\int_0^{\chi_*}{\rm d}\chi\;W_\kappa(\chi)\,\delta_m(\chi\hat{\boldsymbol n},\chi),\nonumber\\
W_\kappa(\chi)=\frac{3H_0^2\Omega_{\rm m}}{2c^2}\,(1+z)\,\frac{\chi(\chi_*-\chi)}{\chi_*},
\label{eq:kernel}
\end{gather}
where $\chi_*$ is the comoving distance to the last-scattering surface and $W_\kappa$ is the lensing kernel. A void extends over $\sim100\hMpc$ along the line of sight, much less than the scale on which $W_\kappa$ varies, so the kernel can be evaluated at the distance of the void center, $\chi_v$ (thin-lens approximation). For a spherical matter profile $\delta_m(r)$, the convergence at angle $\theta$ from the center is then
\begin{equation}
\kappa(\theta)=\frac{3H_0^2\Omega_{\rm m}}{2c^2}\,(1+z_v)\,\frac{\chi_v(\chi_*-\chi_v)}{\chi_*}\int_{-\infty}^{\infty}{\rm d}l\;\delta_m\!\left(\sqrt{\chi_v^2\theta^2+l^2}\right),
\label{eq:kappa}
\end{equation}
which is $W_\kappa(\chi_v)$ times the projected density contrast. Scaling all distances by the void size, $\theta=x\,\theta_v$ and $l=u\,R_v$, Eq.~(\ref{eq:kappa}) becomes
\begin{gather}
\kappa(x)=W_\kappa(\chi_v)\,R_v\,\Sigma(x),\nonumber\\
\Sigma(x)=2\int_0^{\infty}{\rm d}u\;\delta_m\!\left(R_v\sqrt{x^2+u^2}\right),
\label{eq:sigma}
\end{gather}
so that the dimensionless projected profile $\Sigma(x)$ is common to all voids for a given $\delta_m(r/R_v)$, and only the factor $W_\kappa(\chi_v)R_v$ changes from void to void. For the two-dimensional voids, which are defined in slices of depth $D=215\hMpc$, the line-of-sight integral is replaced by the depth of the slice times the measured projected profile,
\begin{equation}
\kappa_{\rm 2D}(x)=W_\kappa(\chi_v)\,D\,\frac{\delta_{\rm 2D}(x)}{b_{\rm QSO}},\qquad
\delta_{\rm 2D}(x_k)=\frac{\sum_iN_{{\rm q},i}(x_k)}{\sum_i\alpha_{s_i}N_{{\rm r},i}(x_k)}-1,
\label{eq:kappa2d}
\end{equation}
where the counts of quasars and randoms of the slice of each void are summed over the voids in annulus $k$. For a void that fits in its slice, Eq.~(\ref{eq:dilution}) makes this template equal to the three-dimensional one. The filter acts in harmonic space. For an azimuthally symmetric profile the multipoles and the filtered profile are Hankel transforms,
\begin{gather}
\kappa_L=2\pi\int_0^{\infty}\theta\,{\rm d}\theta\;\kappa(\theta)\,J_0(L\theta),\nonumber\\
\kappa^F(\theta)=\int_0^{\infty}\frac{L\,{\rm d}L}{2\pi}\;F_L\,\kappa_L\,J_0(L\theta),
\label{eq:hankel}
\end{gather}
where $J_0$ is the Bessel function of order zero and $F_L$ is the Wiener filter applied to the map (Sec.~\ref{sec:fit}). The template of void $i$ in annulus $j$, $\tau_{ij}$, is the area-weighted mean of $\kappa^F$ over that annulus, the analog of Eq.~(\ref{eq:annulus}) for a smooth profile. Because the filter removes the largest and the smallest scales, the filtered template is shallower in the center than the unfiltered one and acquires a weak positive ring outside $\theta_v$ even for an uncompensated profile, so the template has to pass through the filter applied to the data. We use two models for $\delta_m$. For the Popcorn and two-dimensional voids, the baseline is the stacked quasar profile around the voids, measured with the full weighted sample and the official randoms, divided by the linear bias, $\delta_m=\delta_g/b_{\rm QSO}$. An amplitude $A=1$ then means that the matter deficit equals the quasar deficit scaled by the linear bias. For the Sparkling voids, whose quasar profile is dominated by shot noise, the baseline is the matter profile measured around the voids found with the same criterion in the AbacusSummit proxy, so that $A=1$ is the $\Lambda$CDM prediction for that selection, including its shot-noise voids. For subsets of the Sparkling voids we build the template from the box voids split in the same way. In the box, the matter profile is the mean over the $N_{\rm b}$ voids of the matter density in spherical shells around each center, in units of the radius of that void,
\begin{equation}
\delta_m(r_k)=\frac{1}{N_{\rm b}}\sum_{v=1}^{N_{\rm b}}\left[\frac{\rho_m(r_k\,R_v\,|\,v)}{\bar\rho_m}-1\right],
\label{eq:boxprof}
\end{equation}
where $\rho_m(r\,|\,v)$ is the mean density of the $12.5\hMpc$ cells whose centers lie in the shell of scaled radius $r_k$ around void $v$. The error of $\delta_m(r_k)$ is the scatter between voids divided by $\sqrt{N_{\rm b}}$, and the profile enters Eq.~(\ref{eq:sigma}) in place of the quasar profile.

Shot-noise voids are not expected to lens, so for the Popcorn and two-dimensional voids the template of each void is multiplied by the purity of its radius bin, and the model for the data vector of Eq.~(\ref{eq:dvec}) is
\begin{equation}
t_j=\frac{\sum_i w_i\,p(R_i)\,\tau_{ij}}{\sum_i w_i},\qquad d_j=A\,t_j+n_j,
\label{eq:model}
\end{equation}
where $n_j$ is the noise and the weights $w_i$ are those of Eq.~(\ref{eq:stack}). The purity $p(R_i)$ is that of the radius bin of void $i$, measured in seven bins of $\Reff$ with Eq.~(\ref{eq:purity}). When the voids are weighted by purity, $w_i=p(R_i)$, each void enters both the stack and the model with weight $p(R_i)$. The weighting thus changes both the data vector and the model, and $A$ keeps the same meaning. For the Sparkling voids the box template already contains the shot-noise voids of the same selection, and no purity factor is applied.

\label{sec:fit}%

Before stacking, each map is filtered in harmonic space. The reconstructed convergence is the true one plus a reconstruction noise and, for quadratic estimators, a mean field produced by the mask and by anisotropies of the instrumental noise, $\hat\kappa_{LM}=\kappa_{LM}+\kappa^{\rm MF}_{LM}+n_{LM}$, where signal and noise have spectra $C_L$ and $N_L$.
We look for the linear filter $\kappa^F_{LM}=F_L(\hat\kappa_{LM}-\kappa^{\rm MF}_{LM})$ that minimizes the mean-square error $\langle|\kappa^F_{LM}-\kappa_{LM}|^2\rangle=(1-F_L)^2C_L+F_L^2N_L$. Setting its derivative with respect to $F_L$ to zero gives the Wiener filter,
\begin{gather}
\kappa^F_{LM}=F_L\left(\hat\kappa_{LM}-\kappa^{\rm MF}_{LM}\right),\nonumber\\
F_L=\begin{cases}\dfrac{C_L^{\rm fid}}{C_L^{\rm fid}+N_L}=1-\dfrac{N_L}{C_L^{\rm fid}+N_L}, & L_{\rm min}\le L\le L_{\rm max},\\[2mm] 0, & \text{otherwise,}\end{cases}
\label{eq:wiener}
\end{gather}
where the signal spectrum is replaced by the fiducial one, $C_L\to C_L^{\rm fid}$, and $0\le F_L\le1$. We use $(L_{\rm min},L_{\rm max})=(8,2048)$ for PR4 and $(40,2048)$ for ACT DR6; the lower cut of ACT follows the baseline range of its lensing analysis \citep{Qu2024}, where the largest scales of the reconstruction are not used. The curl map of ACT is filtered with the baseline $F_L$, so that the null test passes through the same operation as the data. The filtered map is synthesized at $N_{\rm side}=2048$ for PR4 and 1024 for ACT, masked, and degraded to the resolution of the stack, $N_{\rm side}=512$.  For a Gaussian signal with Gaussian noise, $F_L$ is the optimal linear estimate of $\kappa_{LM}$: it keeps the multipoles where the signal dominates and suppresses those dominated by noise, with $F_L=1/2$ where $C_L^{\rm fid}=N_L$. For PR4, $F_L$ peaks at about 0.55 near $L=40$ and falls to 0.20 at $L=200$ and below 0.1 above $L=300$; for ACT DR6 it is 0.72 at $L=40$ and 0.36 at $L=200$. The filter is a smooth low-pass filter at the void scale, $L\simeq\pi/\theta_v\simeq200$, and ACT retains more of the small-scale signal. Because the same $F_L$ multiplies the data, the simulations (Eq.~\ref{eq:gsims}), and the templates (Eq.~\ref{eq:hankel}), the filter alters the profile shape that we predict but leaves the amplitude $A$ unchanged. In configuration space the filter is a convolution with a kernel whose core, $0.17^\circ$ (PR4) and $0.11^\circ$ (ACT) in half width, is much smaller than $\theta_v\simeq1.2^\circ$, and whose weak negative lobe, produced by the cut at $L_{\rm min}$, lowers the filtered convergence at the center of a void and adds the positive ring outside $\theta_v$ described in Sec.~\ref{sec:templates}.

Given a data vector $\boldsymbol{d}$ (the stacked profile minus the control stack, possibly concatenating several maps or catalogs), a template $\boldsymbol{t}$, and a covariance $\mathsf{C}$ estimated from $N_s$ realizations, we fit the amplitude by generalized least squares,
\begin{equation}
\hat A=\frac{\boldsymbol{t}^{\rm T}\Psi\boldsymbol{d}}{\boldsymbol{t}^{\rm T}\Psi\boldsymbol{t}},\qquad
\sigma_A^2=\left(\boldsymbol{t}^{\rm T}\Psi\boldsymbol{t}\right)^{-1},\qquad
\Psi=\frac{N_s-N_b-2}{N_s-1}\,\mathsf{C}^{-1},
\label{eq:gls}
\end{equation}
where $N_b$ is the number of bins and the factor in $\Psi$ is the \citet{Hartlap2007} correction for a covariance estimated from a finite number of simulations. Equation~(\ref{eq:gls}) minimizes $\chi^2(A)=(\boldsymbol{d}-A\boldsymbol{t})^{\rm T}\Psi(\boldsymbol{d}-A\boldsymbol{t})$, and the detection significance is $\hat A/\sigma_A=\left[\chi^2(0)-\chi^2(\hat A)\right]^{1/2}$, the square root of the improvement of $\chi^2$ over the null hypothesis $A=0$. When several maps or catalogs are combined, $\boldsymbol{d}$ and $\boldsymbol{t}$ are the concatenations of the individual vectors, for example $\boldsymbol{d}=(\boldsymbol{d}^{\rm PR4},\boldsymbol{d}^{\rm ACT})$, and $\mathsf{C}$ includes the cross-covariance between the blocks, which is estimated from the same realizations. The cross-covariance matters because the PR4 and ACT stacks share the voids and the lensing signal: applying Eq.~(\ref{eq:gls}) to each map in each of 1000 shared random placements of the catalogs, the two amplitudes have a correlation coefficient $\rho\simeq0.21$. Ignoring it, the inverse-variance mean of the two amplitudes would underestimate the error of the combination. In all cases $\mathsf{C}$ is the sample covariance of the data vector $\boldsymbol{d}_s$, voids minus controls with the same weights, measured on $N_s$ realizations.

We estimate $\mathsf{C}$ in two independent ways. The first uses random rotations of the catalogs. All catalogs entering a given data vector, voids and controls, three-dimensional and two-dimensional, are moved together to $(\alpha+\phi,\,\pm\delta)$, with $\phi$ drawn uniformly between $30^\circ$ and $330^\circ$ and an optional reflection in declination, and the stack is repeated on the real map; we use 500 rotations. This preserves the angular clustering and overlap of the catalogs and the correlation between bins and between catalogs, and includes the noise of the map as it is. Its limitation is that a rotated catalog does not fall on the same masked regions as the data, which we correct by rescaling the noise to the number of profiles of the data in each rotation.

The second uses simulated maps. ACT DR6 provides 400 simulated reconstructions, which we pass through the same filter and mask as the data, filtered and masked like the data. Planck PR4 simulations are not public, so we draw 400 Gaussian maps with power $C_L^{\rm fid}+N_L$ and treat them identically. For the joint analysis of the two maps we also generate Gaussian ACT realizations that share the signal of the PR4 ones, so that the common lensing signal enters the cross-covariance. Realization $s$ of the two maps is
\begin{gather}
\kappa^{{\rm PR4},s}_{LM}=\sqrt{C_L^{\rm fid}}\,g^s_{LM}+\sqrt{N^{\rm PR4}_L}\,n^{s}_{LM},\nonumber\\
\kappa^{{\rm ACT},s}_{LM}=\sqrt{C_L^{\rm fid}}\,g^s_{LM}+\sqrt{N^{\rm ACT}_L}\,n'^{\,s}_{LM},
\label{eq:gsims}
\end{gather}
where $g^s_{LM}$, $n^s_{LM}$, and $n'^{\,s}_{LM}$ are independent complex Gaussian fields with unit variance. The common term $g^s_{LM}$ produces the correlation between the PR4 and ACT stacks of the same voids, and the independent noise terms reflect that the two reconstructions use different CMB data. Each realization is filtered with Eq.~(\ref{eq:wiener}), masked, and stacked with the operator of Sec.~\ref{sec:profiles}. As a check, the scatter of the convergence per void in the simulations matches that of the data (0.0133 against 0.0138 for PR4; 0.0168 and 0.0156 for the official and Gaussian ACT simulations against 0.0159 for the data). The simulated covariance is our baseline; the rotations give consistent results (Sec.~\ref{sec:simcov}).

\section{Convergence of Popcorn and tomographic voids}\label{sec:popcorn}

\subsection{The PR4 stack}\label{sec:pr4}

\begin{figure*}[p]\centering
\includegraphics[width=\textwidth]{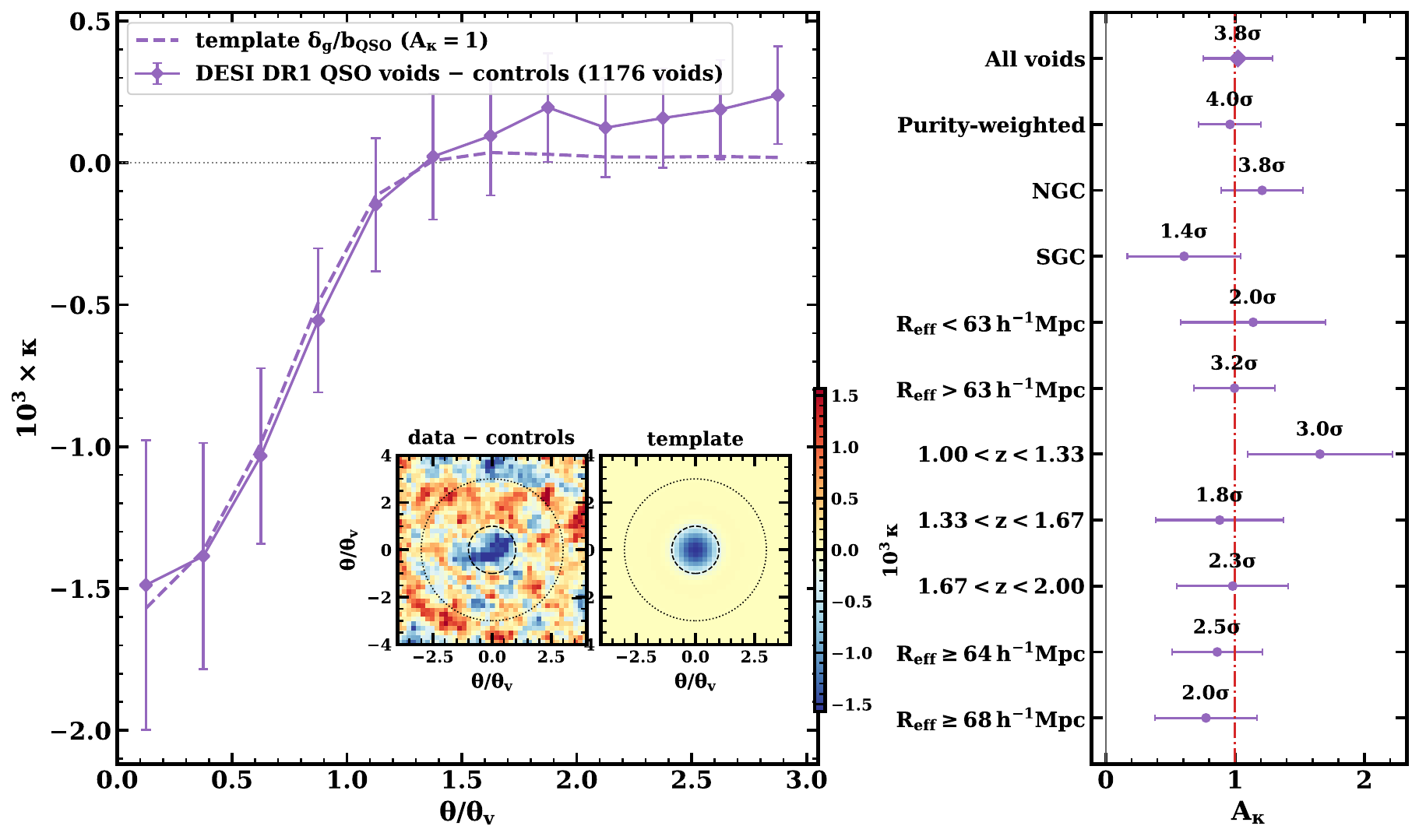}
\caption{Planck PR4 stack of the Popcorn voids. Left: convergence profile of the 1176 quasar voids inside the PR4 mask minus that of the control voids found in the DESI randoms, in 12 annuli of width $0.25\,\theta_v$ out to $3\,\theta_v$, against $\theta/\theta_v$. The error bars come from 500 random rotations of the catalogs. The dashed line is the template $\delta_g/b_{\rm QSO}$, the stacked quasar profile divided by the linear quasar bias and passed through the same Wiener filter, for $A=1$. The insets show the stacked convergence map of the data minus the controls, rescaled to $\theta_v$ and covering $\pm4\,\theta_v$, and the image of the template on the same color scale; circles of radius $\theta_v$ (dashed) and $3\,\theta_v$ (dotted) are overplotted. Right: best-fit amplitude for the full sample (diamond), the purity-weighted stack, the two Galactic caps, the voids below and above the median radius of $63\hMpc$, three bins of redshift, and two cuts in radius, $\Reff\ge64$ and $68\hMpc$; the numbers above each point give the detection significance. The dash-dotted line marks $A=1$ and the solid line $A=0$.}
\label{fig:kappapr4}
\vspace{0.5cm}

\includegraphics[width=\textwidth]{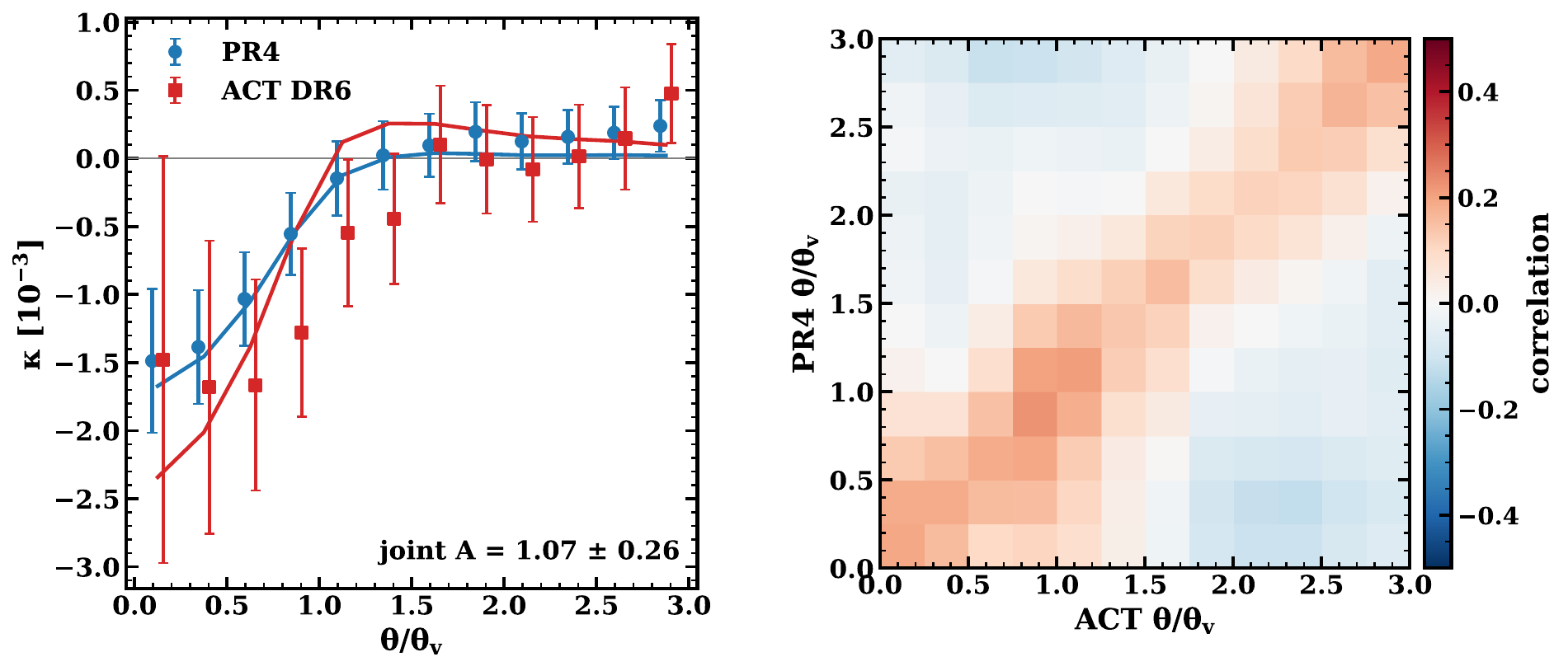}
\caption{Joint stack of the Popcorn voids on Planck PR4 and ACT DR6. Left: convergence profiles of the quasar voids minus the control voids against $\theta/\theta_v$ for PR4 (blue circles, 1176 voids) and ACT DR6 (red squares, 500 voids inside the ACT footprint); the points are offset slightly in $\theta/\theta_v$ for clarity and the error bars give the diagonal errors of the covariance. The solid lines show the template of each map, which differ because of the different filters, multiplied by the best-fit common amplitude, $A=1.07\pm0.26$ without purity weights. Right: correlation coefficient between the PR4 bins (vertical axis) and the ACT bins (horizontal axis), from 1000 random rotations of the catalogs applied to both maps at once. The correlation is positive and at most 0.3, concentrated inside $\theta_v$, where both maps measure the same lensing signal from the same voids; it is included in the joint fit.}
\label{fig:joint}
\end{figure*}

Figure~\ref{fig:kappapr4} shows the PR4 stack of the 1176 Popcorn voids in the PR4 mask, minus the control voids. The convergence is negative inside the void, reaches $(-1.49\pm0.51)\times10^{-3}$ in the innermost annulus, and returns to zero at about $1.3\,\theta_v$; the mean inside $\theta_v$ is $(-1.12\pm0.33)\times10^{-3}$. The zero crossing lies outside the void because the matter removed from the interior is piled up in a compensation wall beyond $\Reff$, and the projection along the line of sight and the filter both spread the deficit outward. The template describes the shape of the profile well, with an amplitude $A=1.02\pm0.27$ ($3.8\sigma$), or $0.96\pm0.24$ ($4.0\sigma$) with purity weights, using rotation errors. The stacked image, rescaled to $\theta_v$, shows a coherent central deficit at the position predicted by the template.

The signal is present in every subset (Fig.~\ref{fig:kappapr4}, right): $1.21\pm0.31$ in the NGC and $0.61\pm0.44$ in the SGC, $1.00\pm0.31$ above $63\hMpc$, and $1.66\pm0.56$, $0.9\pm0.5$, and $1.0\pm0.4$ in three bins of redshift between 1 and 2. None of the differences is significant. The Planck 2018 map gives $A=1.17\pm0.30$.

The mock voids are the most direct test of the whole procedure. They have the sizes, redshifts, footprint, and shot-noise fraction of the data voids but no physical relation to the real CMB. Stacked on the PR4 map like the data, the eight mock catalogs give amplitudes between $-0.33$ and $0.27$, with a mean of $0.01$ and a scatter of $0.20$, comparable to the statistical error of the data. The control voids against random positions give $-0.10\pm0.17$. The data lie about $5\sigma$ above the mock distribution. Projecting the matter profile of the voids found by Popcorn in the AbacusSummit proxy through the same filter, and fitting it with the data template, gives the $\Lambda$CDM expectation, $A_{\Lambda{\rm CDM}}=0.98$. The PR4 measurement is what $\Lambda$CDM predicts for this selection.

\label{sec:joint}%

ACT DR6 covers 500 of the voids. Figure~\ref{fig:joint} shows both profiles with the fit of a common amplitude. The two maps agree in shape, with ACT slightly deeper in the center, as expected because its filter keeps more of the signal on the scale of the voids ($F_L=0.36$ at $L=200$, against 0.20 for PR4), and the correlation of their amplitudes, $\rho=0.21$ with rotations and 0.25 with simulations, comes from the shared lensing signal and the overlapping voids. The bin-to-bin correlation between the maps (Fig.~\ref{fig:joint}, right) is at most 0.3, concentrated inside $\theta_v$, where the lensing signal of the voids lies. Ignoring it would underestimate the error on the joint amplitude by about 10 percent.

\subsection{The tomographic catalog}\label{sec:2dres}

The two-dimensional voids give a PR4 profile almost identical to that of the three-dimensional ones, with $A=1.12\pm0.30$ without weights and $0.93\pm0.21$ ($4.4\sigma$) with purity weights. Their purity, calibrated with the same random controls (1410 control voids per realization), is low at small radii, between 6 and 35 percent below $60\hMpc$, and reaches 85 percent above $80\hMpc$. With about 390 real voids they reach the same significance as the roughly 580 real three-dimensional voids, because each two-dimensional void integrates a cylinder of $215\hMpc$ along the line of sight.

We tested the robustness of the two-dimensional catalog in two ways. Run on the eight mocks and stacked on the real PR4 map, the two-dimensional finder gives mean amplitudes of $-0.13$ without weights and $-0.20$ with weights, with a scatter of 0.10--0.11 between mocks. Every mock is within $2.3\sigma$ of zero, and the common offset reflects a single fluctuation of the one map that all mocks share. Changing the number of slices, the smoothing scale, and the growth threshold gives amplitudes within about $1.5\sigma$ of the baseline.

\label{sec:combine}%

\begin{figure*}\centering
\includegraphics[width=0.88\textwidth]{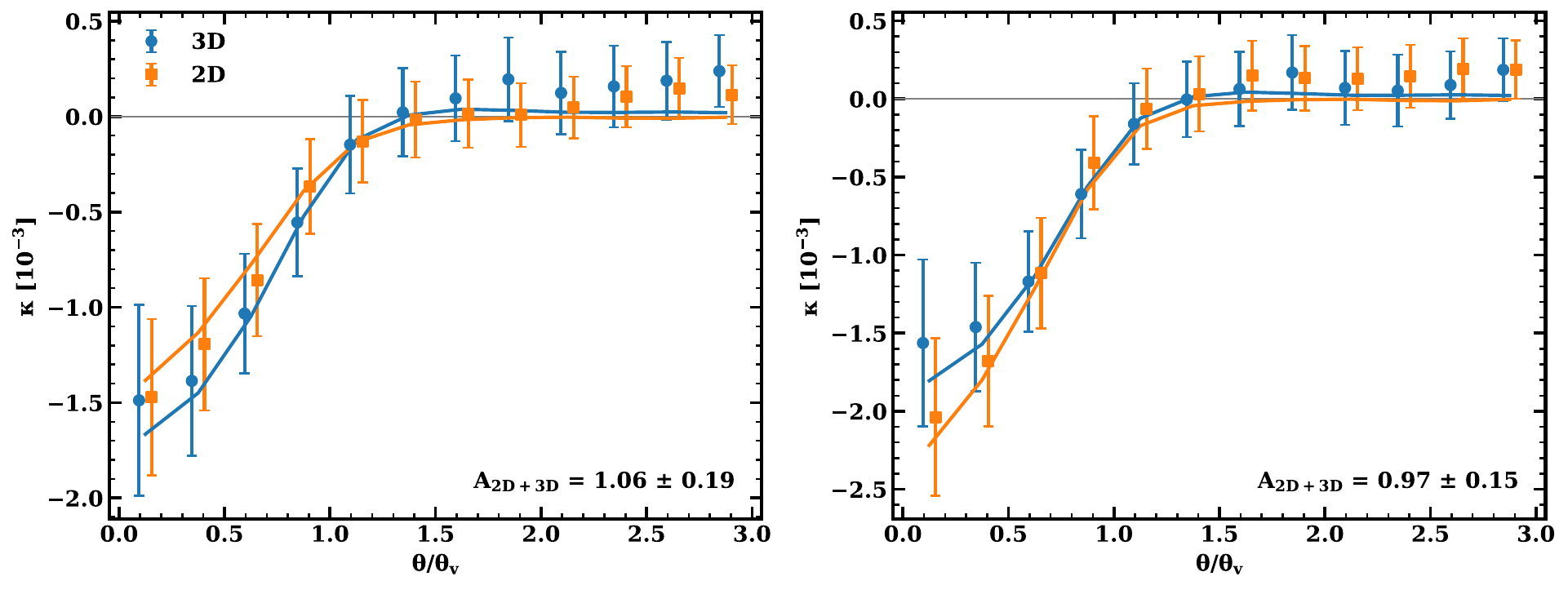}
\caption{Planck PR4 profiles of the three-dimensional (blue) and two-dimensional (orange) voids with the best-fit common amplitude, without weights (left) and with purity weights (right). Errors and the combined amplitude come from 500 joint rotations of all catalogs.}
\label{fig:combine}
\end{figure*}

Because the two catalogs overlap little, their lensing measurements are nearly independent (Fig.~\ref{fig:combine}). We combine them through a joint data vector of 24 PR4 bins with a covariance from 500 rotations applied to all four catalogs at once, which preserves their angular overlap. The two amplitudes are correlated at the level of only 0.02 without weights and 0.06 with weights: after subtracting the controls the remaining noise is dominated by small scales, and the two-dimensional centers are displaced from the three-dimensional ones. The combined PR4 amplitude is $A=1.06\pm0.19$ ($5.5\sigma$) without weights and $0.97\pm0.15$ ($6.3\sigma$) with purity weights.

\subsection{Final amplitude with the simulated covariance}\label{sec:simcov}

\begin{table}
\caption{Lensing amplitudes of the Popcorn and tomographic voids with the covariance from 400 simulations per map, and the significance of each.}
\label{tab:amp}
\centering\small
\begin{tabular}{lcc}
\toprule
data vector & no weights & purity-weighted \\
\midrule
PR4, 3D & $1.05\pm0.25$ (4.1$\sigma$) & $0.94\pm0.23$ (4.2$\sigma$) \\
PR4, 2D & $1.19\pm0.27$ (4.5$\sigma$) & $0.94\pm0.20$ (4.8$\sigma$) \\
PR4, 2D+3D & $1.12\pm0.20$ (5.7$\sigma$) & $0.95\pm0.16$ (6.1$\sigma$) \\
ACT, 3D & $0.96\pm0.31$ (3.1$\sigma$) & $0.90\pm0.27$ (3.3$\sigma$) \\
PR4+ACT, 3D & $0.98\pm0.23$ (4.3$\sigma$) & $0.91\pm0.20$ (4.6$\sigma$) \\
PR4+ACT, 2D & -- & $1.16\pm0.17$ (6.7$\sigma$) \\
PR4+ACT, 2D+3D & $1.19\pm0.17$ (7.0$\sigma$) & $1.09\pm0.13$ (8.0$\sigma$) \\
ACT curl, 2D+3D & $0.31\pm0.17$ & $0.15\pm0.14$ \\
\bottomrule
\end{tabular}
\end{table}

\begin{figure*}\centering
\includegraphics[width=0.88\textwidth]{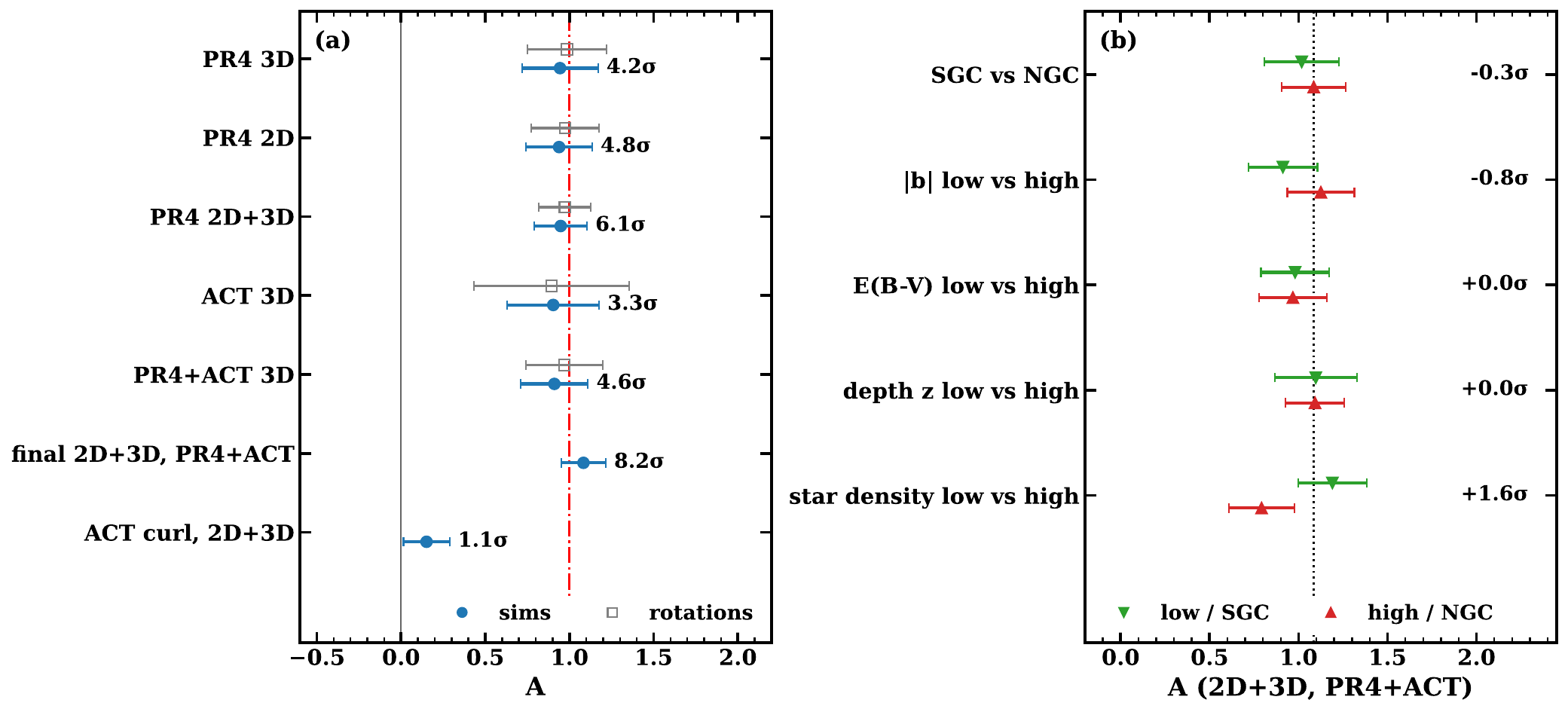}
\caption{(a) Purity-weighted lensing amplitudes with the covariance from simulations (blue circles, with significances) and from catalog rotations (gray squares), for each map and catalog, the final combination, and the ACT curl null test. (b) Final amplitude (2D+3D, PR4+ACT) in halves of the sample split by cap, Galactic latitude, extinction $E(B-V)$, imaging depth in the $z$ band, and stellar density, with the significance of each difference; the dotted line is the full-sample value. The final combination and the depth split use the purity measured separately in each half of the imaging depth.}
\label{fig:simcov}
\end{figure*}

Table~\ref{tab:amp} and Fig.~\ref{fig:simcov} summarize the measurements with the simulated covariance. For PR4 the rotations and the simulations agree: the purity-weighted 2D+3D amplitude changes from $0.97\pm0.15$ to $0.95\pm0.16$. For ACT the rotations overestimated the error, which falls from 0.46--0.52 to 0.27--0.31 with the official simulations, so ACT carries more weight in the combination than the rotations suggested. Combining both maps and both catalogs in a single data vector of 48 bins, with the cross-covariance from simulations that share the lensing signal, we obtain
\begin{align}
A&=1.09\pm0.13\ \ (8.0\sigma,\ \text{purity-weighted}),\\
A&=1.19\pm0.17\ \ (7.0\sigma,\ \text{no weights}),
\end{align}
with $\chi^2=38.2$ and 45.8 for 47 degrees of freedom. We take the purity-weighted value as our main result. Including the noise of the simulated covariance, which Eq.~(\ref{eq:gls}) does not contain, it becomes $A=1.09\pm0.14$ ($7.5\sigma$), the value we quote in the abstract and the conclusions. It uses a single purity for the whole sample; with the purity of the voids measured separately in the two halves of the sample split by imaging depth (Sec.~\ref{sec:sys}) it is $1.08\pm0.13$ ($8.2\sigma$). The unweighted amplitude is raised by the ACT two-dimensional stack, which alone gives $1.94\pm0.36$, $2.6\sigma$ above unity, and whose curl counterpart gives $0.49\pm0.26$ ($1.9\sigma$). With purity weights the ACT two-dimensional amplitude is $1.38\pm0.25$ and the curl null is $0.24\pm0.17$.

\label{sec:sys}%

The ACT curl map, which has the noise properties of the reconstruction but no lensing, gives $0.15\pm0.14$ for the purity-weighted 2D+3D data vector ($1.1\sigma$), with the covariance from the 400 official curl simulations. We also split the voids, and their controls, at the median of five quantities that trace possible imaging or foreground systematics: the Galactic cap, the Galactic latitude $|b|$, the extinction $E(B-V)$, the imaging depth in the $z$ band, and the stellar density from the DESI pixel-weight maps. For each split we fit the two amplitudes jointly, with the covariance of the concatenated data vector from the simulations, and quote their difference in units of its error, which includes their correlation, since the halves are stacked on the same map and partly overlap on the sky. With purity weights all differences are below $1.6\sigma$ (Fig.~\ref{fig:simcov}, right), the largest being the split by stellar density ($1.19\pm0.19$ against $0.79\pm0.19$). Without weights the split by depth reaches $2.4\sigma$ (global $p=0.11$ over the ten tests). It is caused by the purity of the two-dimensional voids, which varies with imaging depth (0.19 and 0.27 in the two halves); with the purity measured in each half the difference is $0.0\sigma$ with weights, and the main amplitude becomes $1.08\pm0.13$ ($8.2\sigma$), a change of $-0.002$.

\subsection{Reconstructed matter profile}\label{sec:hsw}

\begin{figure*}\centering
\includegraphics[width=0.88\textwidth]{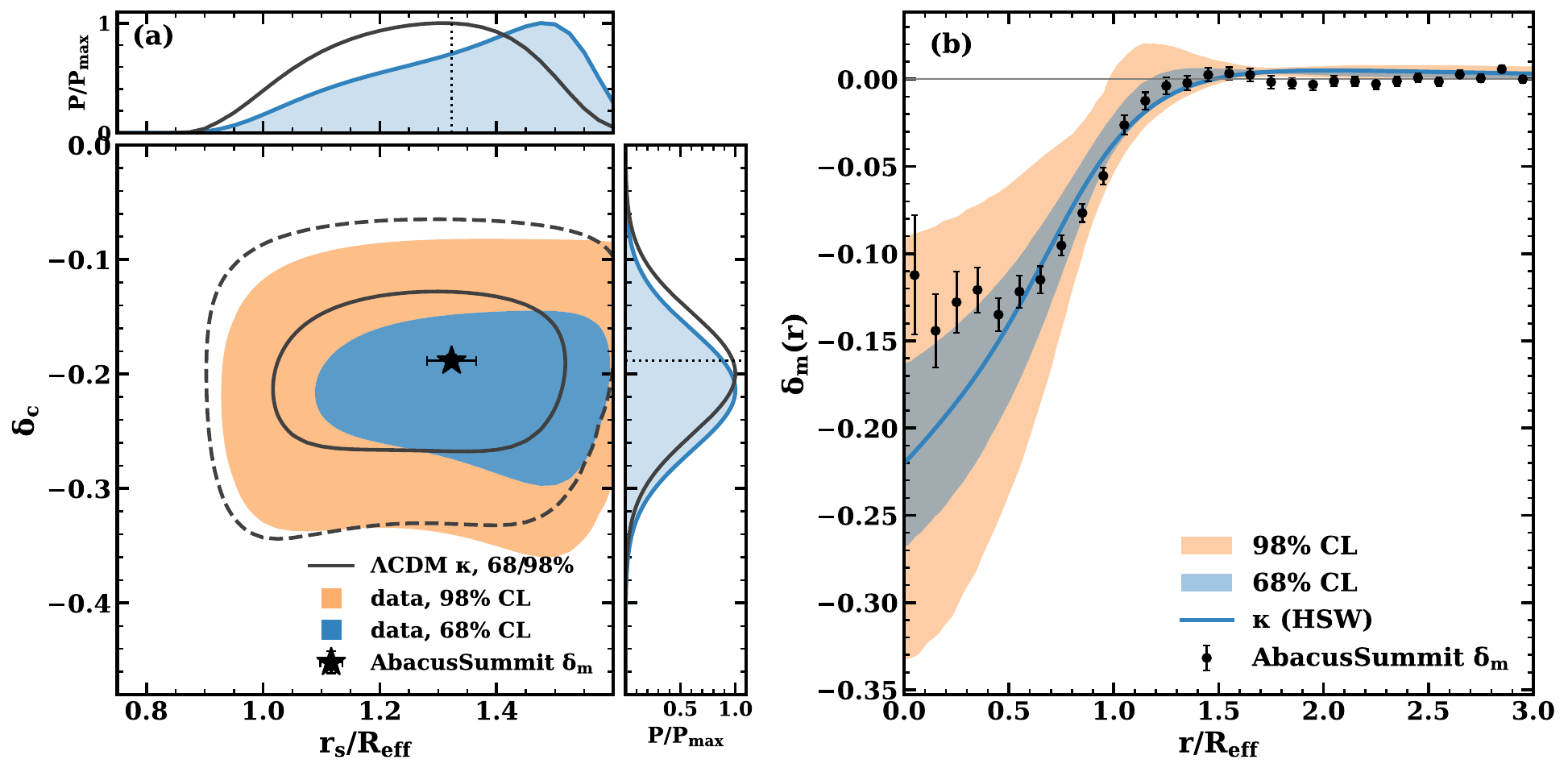}
\caption{Matter profile of the Popcorn voids from the joint PR4 and ACT convergence. (a) 68 (blue) and 98 percent (orange) confidence regions of the HSW parameters $\delta_c$ and $r_s/\Reff$, with the fit of the AbacusSummit matter profile (star) and the 68 (solid) and 98 percent (dashed) regions obtained by fitting the $\Lambda$CDM convergence of the box, projected on the data voids and processed like the data, with the same covariance (gray lines). The side panels show the one-dimensional marginal posteriors of $r_s/\Reff$ (top) and $\delta_c$ (right), each scaled to a maximum of one, for the data (blue) and the $\Lambda$CDM convergence (gray); the dotted lines mark the AbacusSummit fit. (b) Reconstructed $\delta_m(r)$ (line, with the 68 percent band in blue and the 98 percent band in orange) and the matter profile measured around the Popcorn voids in the AbacusSummit proxy (points).}
\label{fig:hswpop}
\end{figure*}

The amplitude measures the normalization of a template, whereas the shape of the convergence profile constrains the matter profile itself. We model $\delta_m(r)$ with the profile of Hamaus, Sutter, and Wandelt (HSW) \citep{Hamaus2014},
\begin{equation}
\delta_m(r)=\delta_c\,\frac{1-(r/r_s)^{\alpha}}{1+(r/R_v)^{\beta}},
\label{eq:hsw}
\end{equation}
with the central contrast $\delta_c$ and the compensation radius $r_s$ free, and the slopes $\alpha$ and $\beta$ fixed by $r_s/R_v$ through the relations calibrated on simulations by \citet{Hamaus2014},
\begin{equation}
\alpha=4-2\,\frac{r_s}{R_v},\qquad
\beta=\begin{cases}17.5\,r_s/R_v-6.5, & r_s/R_v<0.91,\\ 18.4-9.8\,r_s/R_v, & r_s/R_v\ge0.91.\end{cases}
\label{eq:hswslopes}
\end{equation}
The profile vanishes at $r=r_s$, is negative inside, and positive outside, where it forms the compensation wall. The integrated contrast within $r$,
\begin{equation}
\Delta_m(r)=\frac{3}{r^3}\int_0^r\delta_m(r')\,r'^2\,{\rm d}r',
\label{eq:intcontrast}
\end{equation}
approaches zero at large $r$ for compensated voids, stays negative for undercompensated ones, and becomes positive for overcompensated ones. We identify $R_v$ with $\Reff$, project Eq.~(\ref{eq:hsw}) with Eqs.~(\ref{eq:sigma}) and (\ref{eq:hankel}) for each void, filter it, and fit the joint PR4 and ACT stack of the three-dimensional voids. Since the convergence is linear in $\delta_c$, the model is $\boldsymbol{t}(\delta_c,r_s)=\delta_c\,\boldsymbol{u}(r_s)$, where $\boldsymbol{u}$ is the template of Eq.~(\ref{eq:model}) for $\delta_c=1$ without the purity factor, and we evaluate
\begin{equation}
\mathcal{P}(\delta_c,r_s)\propto\exp\left[-\frac{1}{2}\left(\boldsymbol{d}-\delta_c\,\boldsymbol{u}(r_s)\right)^{\rm T}\Psi\left(\boldsymbol{d}-\delta_c\,\boldsymbol{u}(r_s)\right)\right]
\label{eq:hswpost}
\end{equation}
on a grid with flat priors $-1\le\delta_c\le0.5$ and $0.6\le r_s/\Reff\le1.6$, quoting the means and standard deviations of the marginal distributions. For a fixed $r_s$ the posterior is Gaussian in $\delta_c$, with mean and width given by Eq.~(\ref{eq:gls}) with $\boldsymbol{t}=\boldsymbol{u}(r_s)$,
so the information on $r_s$ comes only from the shape of $\boldsymbol{u}(r_s)$: a larger $r_s$ moves the zero crossing of $\delta_m$ outward, narrows the compensation wall, and shifts the zero crossing of the filtered convergence to larger $\theta/\theta_v$. The degeneracy between the two parameters (Fig.~\ref{fig:hswpop}a) arises because a deeper interior can be partly compensated in projection by a higher wall. The box profile is fitted with the same function by least squares over $r<3\,\Reff$, with the errors of the box measurement. The result is $\delta_c=-0.21\pm0.05$ and $r_s/\Reff=1.34\pm0.16$ (Fig.~\ref{fig:hswpop}), where the upper end of $r_s$ is limited by the prior at 1.6 and $r_s\gtrsim1.0\,\Reff$ at 95 percent confidence. The Popcorn voids in the AbacusSummit proxy have $\delta_c=-0.19\pm0.01$ and $r_s/\Reff=1.32\pm0.04$. The lensing reconstructs both the depth and the compensation radius of the $\Lambda$CDM matter profile of these voids. A matter contrast of $-0.2$ is about the quasar contrast of the voids divided by the quasar bias, which is the content of the template, and $r_s>\Reff$ means that the density stays below the mean out to beyond the void radius, as for voids that are still expanding into a large underdense region. Because the Wiener filter and the projection can bias the fitted parameters, we also project the box matter profile on the data voids, pass it through the same filters, masks, and stacking operator, and fit this noiseless $\Lambda$CDM convergence with the same model vectors and covariance as the data. It gives $\delta_c=-0.20\pm0.05$ and $r_s/\Reff=1.26\pm0.15$, close to the direct fit of the box profile, so the filtering does not bias the HSW parameters of our analysis, and its posterior overlaps that of the data (Fig.~\ref{fig:hswpop}a); the data and the $\Lambda$CDM convergence differ by $\Delta\delta_c=-0.01$ and $\Delta r_s=0.08\,\Reff$, with $\Delta\chi^2=0.2$ for two parameters. Correcting $\delta_c$ for the purity, that is, assuming that shot-noise voids have $\delta_m\simeq0$ and replacing $\boldsymbol{u}$ by the template with the purity factor of Eq.~(\ref{eq:model}), the real voids have $\delta_c=-0.44\pm0.11$, close to $\delta_c/\bar p$ with the mean purity $\bar p=583/1245=0.47$.

We also split the voids in three bins of radius and three of redshift and compared each with its own $\Lambda$CDM prediction, obtained from the box profile projected on the voids of that bin and, in redshift, scaled by the ratio of the quasar bias at the mean redshift of the bin to that at $z=1.52$, with $b_{\rm QSO}(z)=0.278\left[(1+z)^2-6.565\right]+2.393$ \citep{Laurent2017}. Each bin is fitted with its own template and covariance. The ratios of data to prediction in redshift are $1.31\pm0.46$, $0.81\pm0.42$, and $0.90\pm0.48$, with a mean of $0.99\pm0.26$ and $\chi^2=0.7$ for three bins, and the size bins give $\chi^2=0.3$. This is a 26 percent test of the growth of the void profile at $z\simeq1.5$, consistent with $\Lambda$CDM but not yet sensitive to evolution within $1<z<2$.

\subsection{Tracer density and luminosity}\label{sec:lum}

Two properties of the tracers could limit the measurement. The density sets how many voids are real, through the Poisson noise of the counts, whereas the luminosity sets the bias, and a more biased tracer empties more strongly for the same matter deficit. In order to separate the two effects, we repeated the full analysis, including the shot-noise radius, the random calibration, three mocks, and the PR4 stack, on sparser samples at 70, 50, and 30 percent of the homogenized density, built in two ways at each density: the brightest quasars in each redshift bin of width 0.02, ranked by their absolute magnitude in the $r$ band, and random subsamples. Comparing the two at equal density separates the effect of the tracer density from that of the luminosity, and hence the bias, of the tracers. Lowering the density raises $\Rshot$ to 67, 78, and $90\hMpc$, as expected from $\Rshot\propto n_0^{-1/3}$, and the number of real voids falls steeply, from 583 to about 300, 70, and 36, because the abundance of real voids drops exponentially above the characteristic radius of the Schechter function (Eq.~\ref{eq:vsfmodel}). The lensing significance falls from $3.8\sigma$ to $3.0\sigma$ at 70 percent (random subsample) and to $\lesssim1.7\sigma$ at 50 percent and below. At equal density the brightest quasars give neither more real voids nor a higher significance than random subsamples, and at 70 percent they do worse ($1.1\sigma$). A higher bias would deepen the tracer contrast of a real void, $\delta_g\simeq b\,\delta_m$, and make it easier to detect, but the clustering of quasars depends only weakly on luminosity, so the increase in bias is small, while the Poisson noise, which decides whether a sphere passes the threshold, depends only on the density. Splitting the full catalog by the density of the quasars removed by the homogenization inside the voids, or by the density of the void wall, does not increase the signal either: none of the three subsamples departs from the full-sample amplitude by more than about $2\sigma$. The lensing signal of quasar voids is set by the number of real voids, that is, by the tracer density.

\label{sec:testsummary}%

Several further tests support the amplitude of Sec.~\ref{sec:simcov} (Appendix~\ref{sec:apptests}, Fig.~\ref{fig:tests}). The eight DR1 mocks, the ACT curl map ($0.15\pm0.14$), and 500 rotated catalogs, whose mean amplitude is $-0.003\pm0.009$ and none of which reaches the data, show no spurious signal (Sec.~\ref{sec:sys}). Maps from which the thermal Sunyaev--Zel'dovich (tSZ) effect or the cosmic infrared background (CIB) was removed before the reconstruction change the amplitude by less than its error, and so does removing the voids whose profiles reach the edges of the quasar footprint or of the CMB mask. The noise of the covariance, which adds 0.049 in quadrature, is included in the adopted value, $A=1.09\pm0.14$; adding in quadrature every shift measured by the tests gives a conservative $A=1.09\pm0.17$ ($6.6\sigma$). Finally, the result does not depend on the threshold of the finder (Sec.~\ref{sec:varydth}). None of these tests moves the amplitude by more than its error.

\section{Convergence of Sparkling voids}\label{sec:sparkling}

\subsection{Overcompensated voids lens positively}\label{sec:sparkstack}

\begin{figure*}\centering
\includegraphics[width=0.88\textwidth]{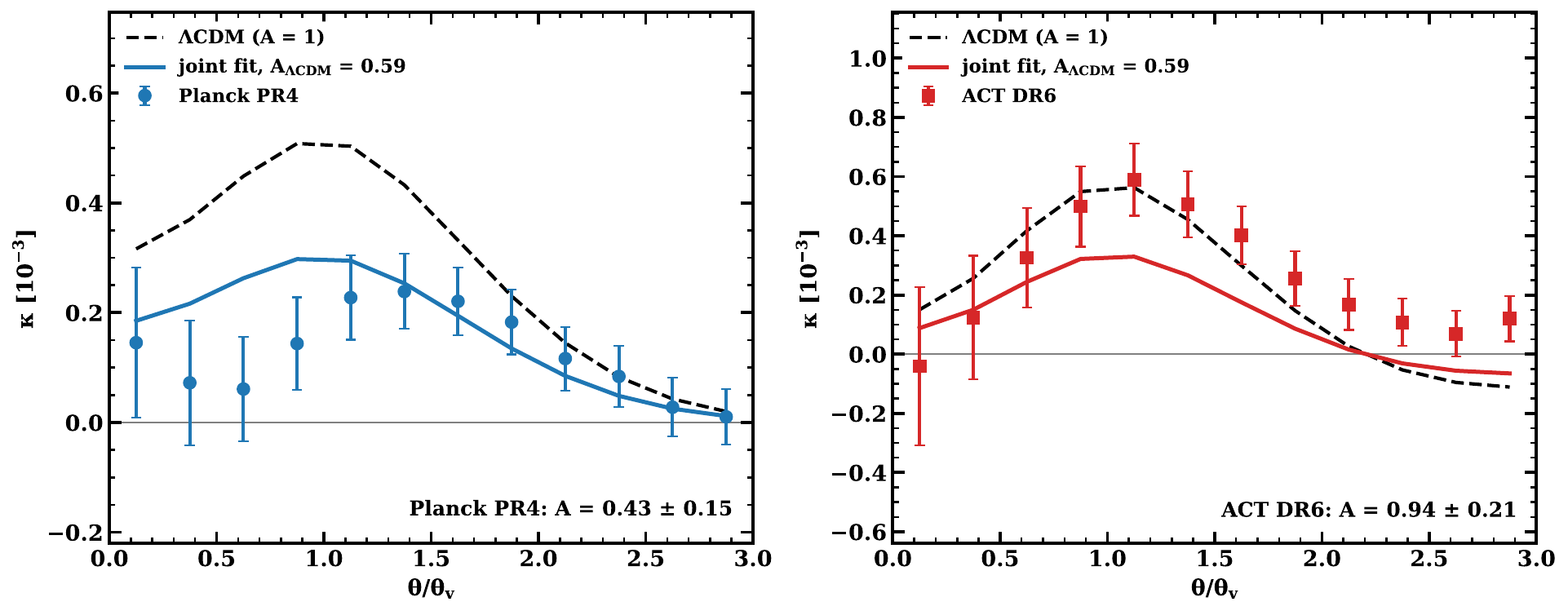}
\caption{Stacked convergence of the 16\,557 Sparkling voids minus the control voids, for Planck PR4 (left) and ACT DR6 (right), with the $\Lambda$CDM prediction from voids found with the same criterion in the AbacusSummit proxy (dashed, $A=1$) and the joint best fit (solid, $A=0.59$). Errors are from 400 simulations per map.}
\label{fig:sparkstack}
\end{figure*}

The Sparkling voids give a qualitatively different signal (Fig.~\ref{fig:sparkstack}). After subtracting the controls, the convergence is positive at all radii, with a maximum near $\theta=\theta_v$ and a mean of about $0.2\times10^{-3}$ in PR4 and $0.5\times10^{-3}$ in ACT. This is the $\Lambda$CDM expectation for this selection. In the AbacusSummit proxy, the voids found with the same criterion have a shallow interior, $\delta_m\simeq-0.09$, against $-0.2$ for the Popcorn voids, and a compensation wall between $R$ and $2R$ that contains more mass than is missing inside (Fig.~\ref{fig:sparkhsw}). They are overcompensated, and once projected along the line of sight the wall dominates. The catalog is also 81 percent S-type voids, the population that the excursion-set model associates with collapsing, overcompensated voids \citep{Sheth2004,Ceccarelli2013}.

Relative to this prediction, the amplitudes with the simulated covariance are $A=0.43\pm0.15$ for PR4, $0.94\pm0.21$ for ACT, and $0.59\pm0.13$ for the joint data vector of 24 bins. The rotations give $0.36\pm0.19$, $0.92\pm0.32$, and $0.49\pm0.18$. Two indications suggest that the simulated errors are too small for this catalog. The joint fit has $\chi^2=41.6$ for 23 degrees of freedom ($p\simeq0.01$), and the eight mocks, processed with our spherical finder and stacked on the real PR4 and ACT maps, give amplitudes ($-0.00$, $0.14$, $-0.05$, $0.04$, $-0.28$, $0.05$, $0.46$, $-0.01$) whose mean is $0.04$, consistent with zero, but whose scatter, 0.21, is 1.47 times their typical simulated error of 0.14. We define the inflation factor as
\begin{equation}
f_{\rm m}=\frac{\sigma_{\rm mock}}{\langle\sigma_A^{\rm sim}\rangle},\qquad
\sigma_{\rm mock}^2=\frac{1}{M-1}\sum_{m=1}^{M}\left(A_m-\bar A\right)^2,
\label{eq:infl}
\end{equation}
with $M=8$ mocks of amplitudes $A_m$ and mean $\bar A$, and apply it to the covariance as $\mathsf{C}\to f_{\rm m}^2\,\mathsf{C}$, which multiplies $\sigma_A$ by $f_{\rm m}$ and leaves $\hat A$ unchanged; for the joint data vector the error grows from 0.13 to $1.47\times0.13=0.19$. The Gaussian simulations do not capture the extra variance of 16\,000 small, closely packed voids whose profiles overlap on the sky. Neighboring voids sample the same large-scale lensing modes, so their profiles are correlated, and the non-Gaussian structure of the real convergence field, absent from the Gaussian maps, adds scatter on the small scales where these voids lie. Inflating the errors by this factor gives our recommended value,
\begin{equation}
A_{\Lambda{\rm CDM}}=0.59\pm0.19,
\end{equation}
a detection at $3.1\sigma$ that is $2.2\sigma$ below the $\Lambda$CDM prediction. The rotations, which include the real map noise and the overlap of the catalog, give a similar error. The ACT curl null gives $0.13\pm0.14$, and the voids found by our own spherical finder in the same data give $0.47\pm0.14$, consistent with the Sparkling sample. The difference between PR4 and ACT, $0.51\pm0.26$ without the correlation between the maps, is a $2\sigma$ fluctuation; ACT alone agrees with $\Lambda$CDM.

With the quasar template $\delta_g/b_{\rm QSO}$ instead of the box prediction, the joint amplitude is $0.22\pm0.05$. This low value does not indicate a missing signal: the tracer profile of mostly shot-noise voids overstates their matter deficit, exactly as for the Popcorn voids before the purity correction, while the template misses the compensation wall. For these voids the box prediction, which contains both effects, is the meaningful reference.

\subsection{Profile of the Sparkling voids}\label{sec:sparkhsw}

\begin{figure*}\centering
\includegraphics[width=0.88\textwidth]{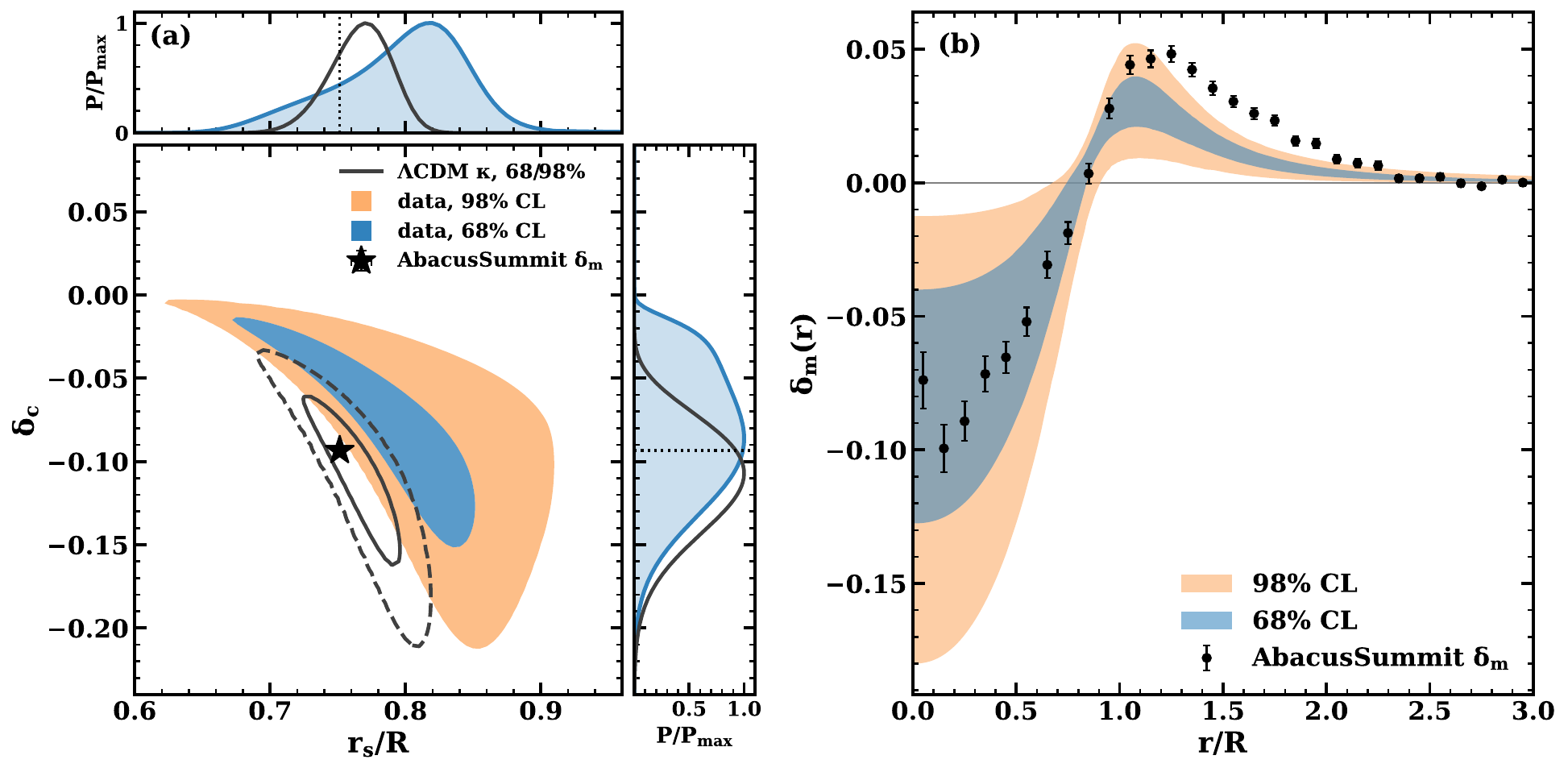}
\caption{Matter profile of the Sparkling voids from the joint PR4 and ACT convergence. (a) 68 (blue) and 98 percent (orange) confidence regions of the HSW parameters $\delta_c$ and $r_s/R$, with the fit of the AbacusSummit matter profile (star) and the 68 (solid) and 98 percent (dashed) regions obtained by fitting the $\Lambda$CDM convergence of the box, projected on the data voids and processed like the data, with the same covariance (gray lines); the side panels show the one-dimensional marginal posteriors, each scaled to a maximum of one, and the dotted lines mark the AbacusSummit fit. (b) Reconstructed $\delta_m(r)$ (68 percent band in blue, 98 percent band in orange) compared with the matter profile around the voids found with the same criterion in the AbacusSummit proxy (points).}
\label{fig:sparkhsw}
\end{figure*}

Fitting Eq.~(\ref{eq:hsw}) to the joint convergence of all Sparkling voids, on a grid with steps of 0.0025 in $\delta_c$ and 0.005 in $r_s/R$, gives $\delta_c=-0.085\pm0.040$ and $r_s/R=0.80\pm0.05$, against $-0.093$ and 0.75 for the voids of the AbacusSummit proxy (Fig.~\ref{fig:sparkhsw}). As for the Popcorn voids, we also fit the $\Lambda$CDM convergence of the box, projected on the data voids and processed like the data, with the same model vectors and covariance: it gives $\delta_c=-0.113\pm0.033$ and $r_s/R=0.77\pm0.02$, and the data differ from it by $\Delta\chi^2=2.2$ for two parameters. A compensation radius smaller than the void radius means that the density rises above the mean already inside $R$, as expected for a void-in-cloud, whereas the Popcorn voids have $r_s\simeq1.3\,\Reff$. For the S-type voids alone we find $\delta_c=-0.080\pm0.038$ and $r_s/R=0.74\pm0.04$, against $-0.088$ and 0.72 in the box. The R-type voids are fewer and their constraints are weak, $\delta_c=0.03\pm0.17$ and $r_s/R=0.94\pm0.38$, against $-0.12$ and 1.11 in the box.

The reconstructed band and the box profile agree in the position of the zero crossing and in the presence of a compensation wall, but the box wall is higher and more extended than the HSW form allows; with a two-parameter profile, the depth of the interior and the height of the wall are degenerate. The HSW parameters of the box voids, obtained with the same fit, match those inferred from the lensing, and this is the relevant comparison.

\label{sec:sparksplits}%

\begin{figure*}\centering
\includegraphics[width=0.88\textwidth]{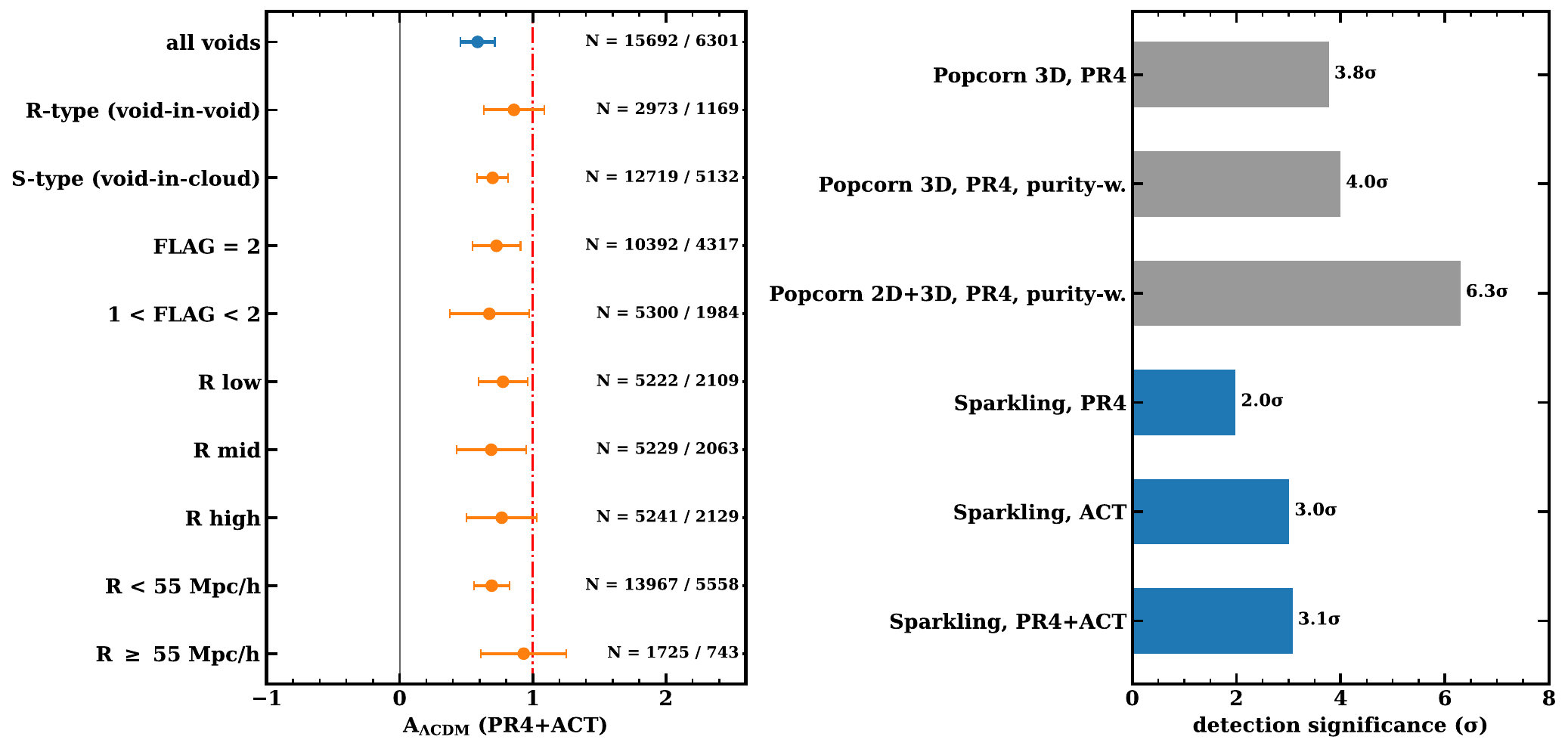}
\caption{Left: joint PR4 and ACT amplitude of the Sparkling voids relative to the $\Lambda$CDM prediction of each subset, for the full sample, R-type and S-type voids, two completeness classes, and bins of radius; the numbers give the voids in the PR4 and ACT masks. Right: detection significance of the Sparkling voids (blue, with errors inflated by the mock scatter) compared with the Popcorn voids on Planck PR4 (gray, rotation errors).}
\label{fig:sparksplits}
\end{figure*}

The Sparkling sample allows splits that the Popcorn catalog does not (Fig.~\ref{fig:sparksplits}). Each subset is compared with its own $\Lambda$CDM prediction, built from the box voids split in the same way. R-type and S-type voids have distinct predicted profiles, the former close to compensated and the latter overcompensated, and the data follow each prediction, with $A=0.86\pm0.23$ and $0.70\pm0.12$, respectively, a difference of $0.7\sigma$. Voids complete out to $2R$ and those complete only within $R$ give $0.73\pm0.18$ and $0.67\pm0.30$, so voids close to the survey edges do not degrade the measurement. Three bins of radius give 0.78, 0.69, and 0.77, with errors of 0.18 to 0.26, and the voids below and above $55\hMpc$ give $0.69\pm0.13$ and $0.93\pm0.32$. There is no trend with radius, although the largest voids, the only ones with a measurable excess over the randoms, are closer to the prediction. Note that these errors are from the simulations; scaled by the factor 1.47, the R/S difference becomes $0.5\sigma$.

\label{sec:sparkR60}%

Following the random-tracer test, we repeated the analysis with the 833 Sparkling voids with $R\ge60\hMpc$ (388 R-type and 445 S-type), of which about two thirds are expected to be real. Two changes to the method were needed. First, only about 60 control voids per random realization survive the equivalent cut, and their stack on the real map adds a common offset to any catalog: the mock voids, cut in the same way, give a mean amplitude of $+0.37$. We therefore subtract instead the mean field from 500 rotations of the voids themselves. Second, with this subtraction the Gaussian simulations no longer describe the noise of the stack: the mock voids give a mean amplitude of $+0.63$ with the simulated covariance, which misses large-scale structure of the real maps that the rotations contain. With the rotation covariance the eight mocks give a mean of $-0.03$ and a scatter of 0.35, smaller than their typical error of 0.47, so we adopt the rotation errors without inflation.

The $\Lambda$CDM prediction now comes from the 46 voids of the box proxy above the equivalent radius, whose matter profile is deeper ($\delta_m\simeq-0.12$ inside $0.5R$) and no longer overcompensated. Relative to it, we find $A=0.80\pm0.30$ for PR4 and $A=0.66\pm0.27$ for PR4 and ACT combined, a $2.4\sigma$ detection consistent with the full catalog ($0.59\pm0.19$) and with $\Lambda$CDM at $1.3\sigma$. With the quasar template the amplitude is $0.26\pm0.10$, or about $0.40\pm0.15$ after dividing by the purity of the cut, again below unity as for the full catalog. The ACT curl map gives $0.35\pm0.20$. R-type and S-type voids above the cut give $1.00\pm0.37$ and $0.07\pm0.42$ relative to their own predictions, a difference of $1.7\sigma$; each prediction rests on about 20 box voids. The cut removes most shot-noise voids, but it also keeps only 5 per cent of the catalog, and the significance falls from $3.1$ to $2.4\sigma$: the many small voids, although mostly spurious, carry real information on the compensation walls around underdensities. For the size of the present sample, the full catalog compared with a simulation that reproduces its selection remains the more precise test.

\subsection{Fragmentation of underdensities by the two finders}\label{sec:overlap}\label{sec:complementary}

The two catalogs probe different parts of the void profile. The Popcorn voids are large, half of them are real, and their lensing measures the deficit of matter in the interior. The Sparkling voids are small, most of them are shot noise, and their lensing measures the compensation walls that surround underdense regions in the quasar distribution. With 13 times more voids, the Sparkling sample gives a lower significance, $3.1\sigma$ against $4.2\sigma$ for the three-dimensional Popcorn voids on PR4 alone, for two reasons: shot-noise voids have little matter deficit, and in small overcompensated voids the interior and the compensation wall cancel partly in projection. Both catalogs agree with their $\Lambda$CDM predictions. Cutting the spherical catalog at $R\ge60\hMpc$ retains mostly real voids but reduces the significance to $2.4\sigma$ (Sec.~\ref{sec:sparkR60}); with later releases such a cut will allow a combined analysis with the Popcorn voids, which share few centers with the spherical ones.

\begin{figure*}\centering
\includegraphics[width=0.88\textwidth]{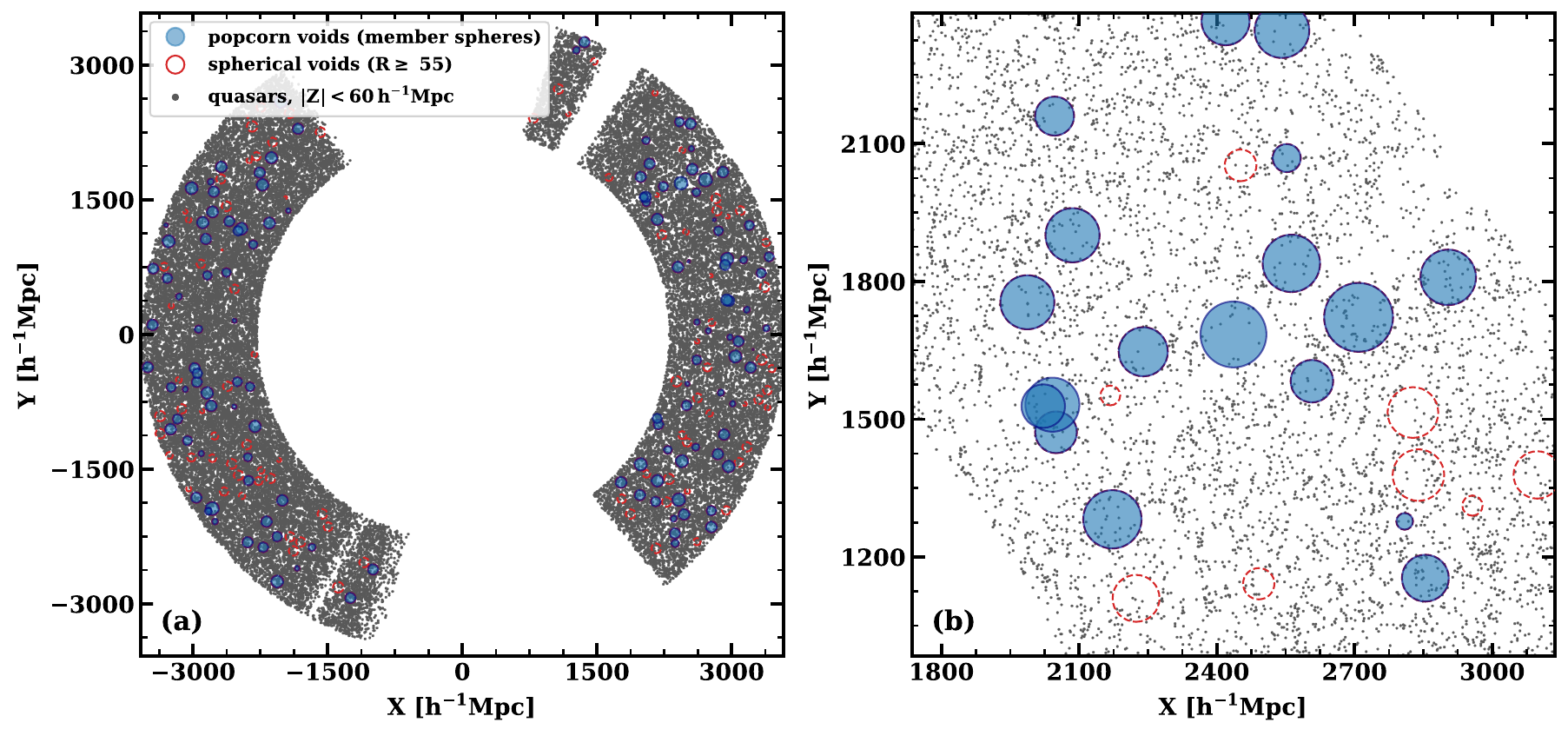}
\caption{Popcorn and spherical voids in a slice through the survey. (a) Quasars in the slab $|Z|<60\hMpc$ around the equatorial plane (gray points), together with the cross-sections cut by the plane $Z=0$ of the Popcorn voids (blue disks, one for each member sphere) and of the spherical voids with $R\ge55\hMpc$ found in the first, spherical stage of the Popcorn finder (red dashed circles). The two arcs are the parts of the slab that fall in the footprint, between the comoving distances of $z=1$ and $z=2$. (b) Enlargement of a $1400\times1400\,h^{-2}$Mpc$^2$ region centered on the densest group of Popcorn cross-sections. Red circles without a blue counterpart are spheres below $\Rshot=59\hMpc$, outside the footprint cut, or removed by the overlap criterion. Quasars appear inside the voids because the slab is projected along $Z$ and contains quasars that lie above or below each void, as well as the quasars that the finder did not use after the homogenization of the sample.}
\label{fig:slab}
\end{figure*}

The two finders select different structures (Fig.~\ref{fig:slab}). Popcorn voids are large, free-form regions with $\Reff\ge59\hMpc$, whereas the 16\,557 Sparkling voids are spheres with a median radius of $40\hMpc$, about 80 percent of them of S type, in overdense environments (Sec.~\ref{sec:sparkfinder}). To compare the samples, we counted the Sparkling centers that fall inside a sphere of radius $\Reff$ around a Popcorn center. Of the Sparkling voids, 910 (5.5 percent) are inside a Popcorn void, while these spheres fill 4.5 percent of the volume covered by both catalogs, so Sparkling centers are only 1.22 times more frequent inside Popcorn voids than at random. Conversely, 67 percent of the Popcorn voids contain at least one Sparkling center, with a mean of 0.73 per void. The Sparkling voids inside Popcorn voids are larger, with a mean radius of $53.9\hMpc$ against $41.5\hMpc$ outside, and are more often of R type (45 percent against 18 percent). They are therefore the sub-voids of the large underdensities found by Popcorn, while most Sparkling voids lie elsewhere.

We split the Sparkling stack into these two subsets and fitted each on PR4 and ACT jointly, with the simulated covariance and the $\Lambda$CDM template of all Sparkling voids from the box proxy (Sec.~\ref{sec:sparkstack}). The full catalog gives $0.59\pm0.13$, the voids outside Popcorn voids $0.68\pm0.14$, and the voids inside $-0.58\pm0.32$; the difference, $-1.26\pm0.34$, is significant at $3.7\sigma$ with these errors and at $2.5\sigma$ after the inflation by 1.47 that the mocks require for this catalog (Eq.~\ref{eq:infl}). The negative amplitude follows from the sign of the template. The template of all Sparkling voids is positive, because these voids are overcompensated, whereas the voids inside Popcorn voids show a negative convergence, with a mean of $(-1.20\pm0.30)\times10^{-3}$ inside $\theta_v$ against $(+0.21\pm0.09)\times10^{-3}$ for the voids outside. With the $\Lambda$CDM template of the R-type voids of the box, which are close to compensated (Sec.~\ref{sec:sparksplits}), the voids inside Popcorn voids give $0.78\pm0.24$ and those outside $-0.37\pm0.11$.

The two catalogs are consistent with each other. Sparkling voids embedded in a Popcorn void lens like voids in voids, with the depth expected for R-type voids and the sign of the Popcorn signal, while the positive convergence of the full Sparkling catalog comes from the small voids in dense regions that Popcorn does not find. This agrees with the splits by environment of Sec.~\ref{sec:sparksplits}, in which each Sparkling subsample follows its own prediction.

The difference between the two finders is itself a measurement. At $1<z<2$ the mean separation of the homogenized quasars is about $37\hMpc$, and a sphere of radius $59\hMpc$ contains only 17 of them on average, so an underdensity is defined by a handful of tracers and the finder decides how it is cut into voids. Popcorn grows each void from its largest empty sphere and accepts further members only above $\Rshot$, so an underdensity is described by one large object, nearly always a single sphere (1.05 members on average). The spherical finder accepts spheres down to about $40\hMpc$ and does not merge them: it fragments the same underdensities into smaller spheres, 0.73 per Popcorn void, and in addition finds many small spheres in the gaps between quasars in denser regions. The lensing shows which of these fragments correspond to underdensities of matter. The Sparkling spheres inside Popcorn voids lens like voids in voids, with a negative convergence, while the many small spheres outside trace overcompensated regions and give a positive one. The comparison therefore separates, in the same data, the interior deficit of large underdensities from the compensation walls around small ones, the two components of the void population that $\Lambda$CDM predicts at these epochs. Because the fragmentation depends on the ratio of the void size to the mean separation of the tracers, it will change with the density of the second DESI data release (DR2), and repeating the comparison then will test whether the balance between the two regimes moves as the simulations predict.

\section{Other values of $\Dth$}\label{sec:varydth}

The threshold sets how empty a region must be to count as a void. A lower threshold selects deeper and rarer underdensities, with a larger fraction of real voids, whereas a higher one admits more voids and more shot noise; if the voids trace matter as $\Lambda$CDM predicts, the amplitude relative to the prediction should not change. We therefore repeat the full Popcorn analysis with $\Dth=-0.6$ and $-0.8$: for each threshold we refit the shot-noise radius of Eq.~(\ref{eq:rshot}), rebuild the voids of the data, the randoms, and the AbacusSummit proxy, and stack them on Planck PR4 with the random voids as controls. Nothing else was changed, and in particular no parameter was tuned on the lensing signal. Table~\ref{tab:varydth} summarizes the results.

\begin{table*}
\caption{Popcorn voids and their PR4 lensing for three values of the threshold.}
\label{tab:varydth}
\centering\small
\begin{tabular}{ccccccccc}
\toprule
$\Dth$ & $\Rshot$ [$h^{-1}$Mpc] & $N_{\rm void}$ & $N_{\rm ctrl}$ & excess & purity & $\rho_{\rm held}/\bar\rho$ & $A$ (purity-weighted) & $A/A_{\Lambda{\rm CDM}}$ \\
\midrule
$-0.6$ & 58.7 & 2442 & $1839\pm20$ & 603 & 0.25 & $0.820\pm0.007$ & $1.13\pm0.27$ & $1.06\pm0.26$ \\
$-0.7$ & 59.1 & 1245 & $662\pm35$ & 583 & 0.47 & $0.742\pm0.012$ & $0.96\pm0.24$ & $1.04\pm0.27$ \\
$-0.8$ & 50.8 & 2011 & $1162\pm11$ & 849 & 0.42 & $0.729\pm0.013$ & $1.03\pm0.24$ & $1.23\pm0.28$ \\
\bottomrule
\end{tabular}
\tablefoot{$\Rshot$ is the shot-noise radius fitted to the spherical size function of the data at each threshold and used as the minimum radius; $N_{\rm ctrl}$ is the mean and scatter of the number of voids in the three DESI random realizations; the purity is $1-N_{\rm ctrl}/N_{\rm void}$; $\rho_{\rm held}/\bar\rho$ is the mean density of the held-out quasars, which were not used to find the voids, inside $0.8\,\Reff$; $A$ is the purity-weighted amplitude of the three-dimensional voids on PR4 relative to the data template, and $A/A_{\Lambda{\rm CDM}}$ the amplitude of all voids fitted directly with the convergence predicted by the box proxy run with the same threshold. The three rows share most of their quasars and are therefore strongly correlated.}
\end{table*}

The thresholds change the catalogs a lot. A shallower threshold, $\Dth=-0.6$, doubles the number of voids, but almost all the new ones are also found in the randoms: the excess grows only from 583 to 603, and the purity falls from 0.47 to 0.25. The shot-noise radius barely moves, because the size function of the noise is still cut at about $59\hMpc$. A deeper threshold, $\Dth=-0.8$, behaves differently from the expectation of Table~\ref{tab:dth}. Because a deeper threshold makes chance voids rarer at a given radius, the noise regime ends at a smaller radius: the shot-noise radius falls to $50.8\hMpc$, close to the radius $R_{\rm P}=52\hMpc$ of Table~\ref{tab:dth}, so the catalog extends to smaller voids, where real underdensities are more numerous. The deeper threshold removes many voids above $59\hMpc$, but the smaller minimum radius more than compensates, and the result is the largest excess of the three, 849 real voids, with a purity of 0.42. The held-out quasars confirm the ranking: inside the voids of the two deeper thresholds their density is 0.73--0.74 of the mean, while the shallow threshold gives 0.82, as expected for a catalog that is three-quarters noise.

\begin{figure}\centering
\includegraphics[width=\columnwidth,trim=0 0 441.5 0,clip]{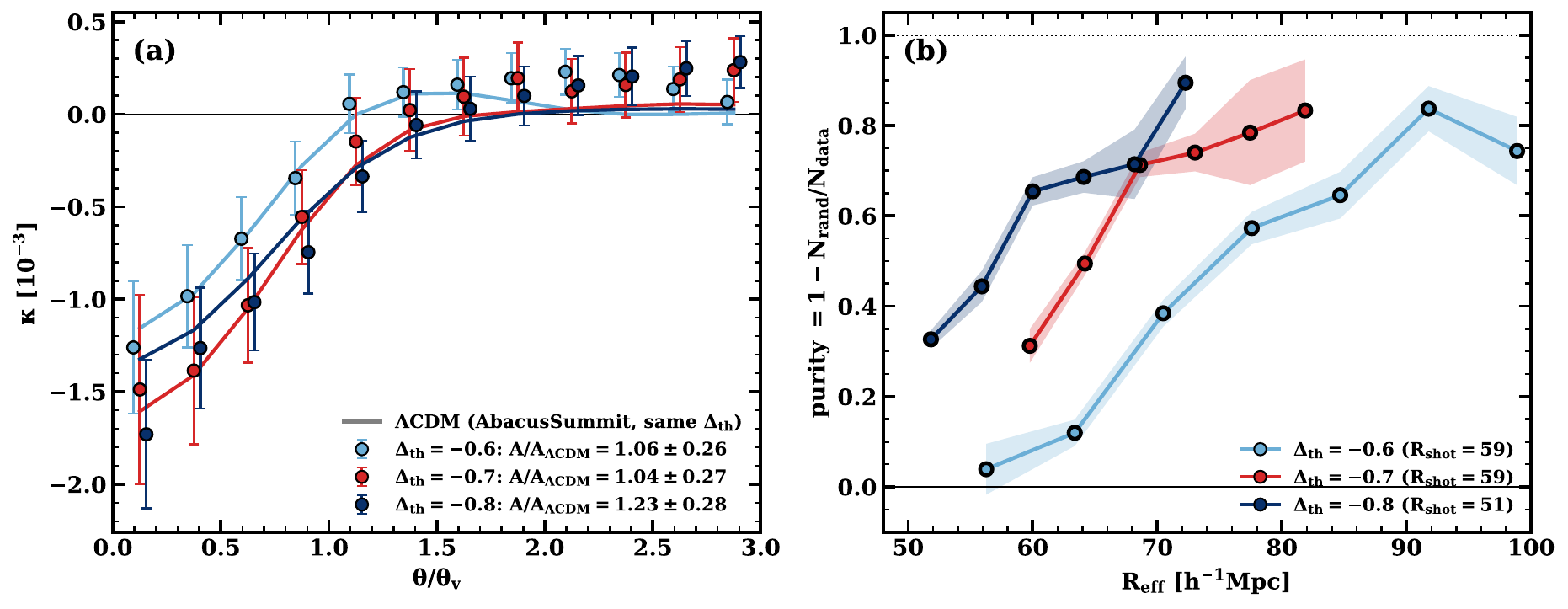}
\caption{Lensing of the Popcorn voids for three values of the threshold: PR4 convergence profiles of all voids, data minus random controls (points, slightly displaced in $\theta/\theta_v$ for clarity), and the $\Lambda$CDM prediction of the AbacusSummit box proxy run with the same threshold (lines), with the amplitude of the data relative to that prediction.}
\label{fig:varydthprof}
\end{figure}

The lensing signal does not follow these changes in the catalogs. Figure~\ref{fig:varydthprof} shows the PR4 convergence profiles of the three catalogs together with the prediction of the box proxy run with the same threshold, which contains no free parameter. All three profiles have the same shape, a central deficit of $(1.3$--$1.7)\times10^{-3}$ that crosses zero at about $1.1\,\theta_v$, and all three follow their own $\Lambda$CDM prediction. Fitted with that prediction, the amplitudes are $1.06\pm0.26$, $1.04\pm0.27$, and $1.23\pm0.28$ for $\Dth=-0.6$, $-0.7$, and $-0.8$. The purity-weighted amplitudes relative to the data template are $1.13\pm0.27$, $0.96\pm0.24$, and $1.03\pm0.24$. The largest difference between thresholds, 0.19 in $A/A_{\Lambda{\rm CDM}}$, is half of the error of the difference that two independent measurements would have, and the real difference is smaller still because the catalogs share most of their quasars. The prediction itself changes with the threshold: for $\Dth=-0.6$ the expected amplitude relative to the data template is 1.38, against 0.96 for $-0.7$ and 0.90 for $-0.8$, because the template, $\delta_g/b$ times the purity, is reduced by the low purity of the shallow catalog. That the data follow these different predictions is a stronger test than a constant amplitude would be.

The threshold enters the measurement only through the selection of the voids, and the box proxy, the controls, and the purity weights all use the same selection, so it changes the number, size, and purity of the voids but not the amplitude relative to $\Lambda$CDM. The threshold $-0.8$ gives a larger excess, but from voids below $59\hMpc$ with low purity, so the error does not decrease, and $-0.6$ adds mainly noise. Physically, the threshold changes which fraction of the catalog is real, not how deep the real voids are: at all three thresholds the real voids have a matter deficit consistent with the $\Lambda$CDM prediction.

\section{Discussion}\label{sec:discussion}

\subsection{Void lensing at lower redshift}\label{sec:lit}

Our main result, $A=1.09\pm0.14$ for the purity-weighted combination of three- and two-dimensional voids on Planck PR4 and ACT DR6, is the first measurement of CMB lensing by voids at $1<z<2$. Its precision, 13 percent, is comparable to the void amplitude of DES Y3 \citep[$0.79\pm0.12$;][]{Kovacs2022} and to the two-dimensional voids of \citet[][$1.02\pm0.17$]{Demirbozan2024}, and its significance, $7.5\sigma$, lies between those of BOSS \citep[3.2 and $5.3\sigma$;][]{Cai2017,Raghunathan2020} and the $14\sigma$ of the photometric Legacy Survey voids \citep{Sartori2025}. It is achieved with about 600 real three-dimensional and 400 real two-dimensional voids, far fewer than in galaxy surveys. Two factors in Eq.~(\ref{eq:kappa}) compensate the small number: the kernel at $z=1.5$ is three times larger than at $z=0.5$, and the column of missing matter, $2R\delta_m$, is two to three times longer for voids of $60\hMpc$ than for the galaxy voids of 20--$30\hMpc$, so each quasar void lenses several times more strongly. The amplitudes are defined differently in each work, through templates from simulations or from the tracer profile, but in all recent analyses that calibrate the template on mocks with the same selection, including ours, the amplitude is consistent with unity. Our result does not support a lensing deficit of voids at higher redshift either: the ratio of data to the AbacusSummit prediction is $0.99\pm0.26$ across three redshift bins, and the matter profile reconstructed from the lensing matches the simulated one in depth and compensation radius.

\begin{figure}\centering
\includegraphics[width=\columnwidth,trim=0 0 385.1 0,clip]{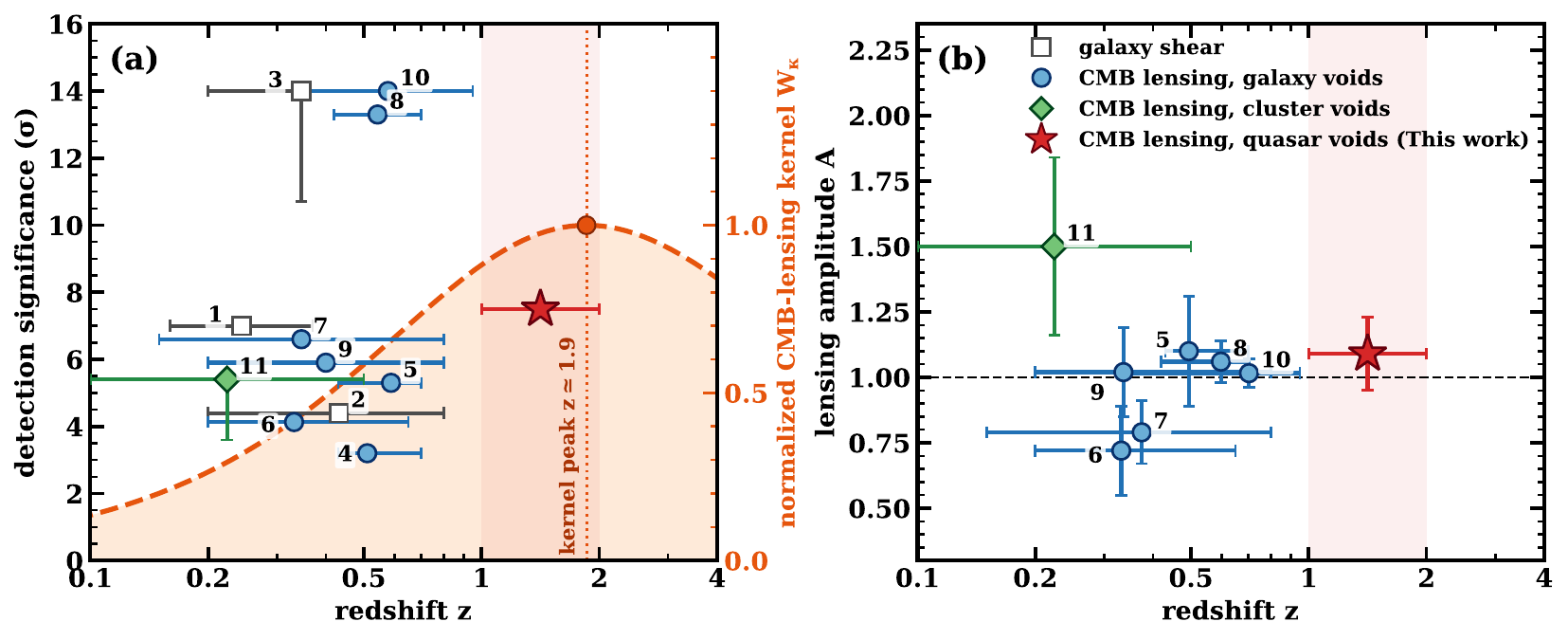}\\[1mm]
\includegraphics[width=\columnwidth,trim=409.0 0 0 0,clip]{fig_voidlens_lit.pdf}
\caption{Published detections of lensing by stacked voids, numbered as in Table~\ref{tab:litlens}. (a) Detection significance against redshift. Horizontal bars show the redshift range of each void sample, the vertical bar of entry 3 spans its two void samples, and the dashed orange curve is the CMB-lensing kernel per unit redshift, normalized to its maximum at $z\simeq1.9$ (dot and dotted line; right axis). The redshift axis is logarithmic in both panels, and the shaded band marks the redshift range of this work. Open squares are galaxy-shear measurements, filled circles CMB-lensing measurements with galaxy voids, the diamond CMB lensing with voids traced by galaxy clusters \citep{Toscano2026}, and the star is this work. (b) Lensing amplitude relative to the $\Lambda$CDM template of each analysis, for the CMB-lensing studies that quote one; the templates come from different simulations (see text), and the dashed line marks $A=1$.}
\label{fig:litlens}
\end{figure}

Table~\ref{tab:litlens} and Fig.~\ref{fig:litlens} collect the published detections of lensing by stacked voids. Voids can also be traced by rich clusters: voids identified with the Sparkling finder in the cluster catalog of \citet{WenHan2024}, which also yields a measurement of baryon acoustic oscillations (BAO) \citep{Richarte2026bao}, give $5.4\sigma$ in Planck PR4 at $0.1<z<0.5$, with $A=1.50\pm0.34$ relative to WebSky voids selected from halos of the same abundance \citep{Toscano2026}; one of us (M.G.R.) tested the stacking code of that work. All of them lie at $z<1$, where the CMB-lensing kernel per unit redshift is still rising (Fig.~\ref{fig:litlens}a); the range $1<z<2$ of our voids contains almost twice as much of the kernel as the whole interval $0<z<1$. The amplitudes (Fig.~\ref{fig:litlens}b) are defined relative to different templates, from the MICE (Marenostrum Institut de Ci\`encies de l'Espai) \citep{Vielzeuf2021,Kovacs2022,Demirbozan2024}, WebSky \citep{CamachoCiurana2024}, Buzzard \citep{Sartori2025}, and Takahashi \citep{Raghunathan2020} simulations and from AbacusSummit in our case, so they are not strictly comparable.

\begin{table*}
\caption{Published detections of lensing by stacked cosmic voids. S/N is the signal-to-noise ratio of the detection; SV denotes the DES Science Verification data, Y1 and Y3 the first and third years of DES, DR the data release, PS1 the first Pan-STARRS telescope, redMaGiC the red-sequence matched-filter galaxy sample of DES, WH the cluster catalog of \citet{WenHan2024}, and 2D two-dimensional.}
\label{tab:litlens}
\centering\footnotesize\setlength{\tabcolsep}{4pt}
\begin{tabular}{rlllccc}
\toprule
 & reference & void tracers & lensing data & redshift & S/N & $A$ \\
\midrule
1 & \citet{Clampitt2015} & SDSS LRGs & galaxy shear (SDSS) & 0.16--0.37 & 7 & -- \\
2 & \citet{Sanchez2017} & DES SV redMaGiC & galaxy shear (DES SV) & 0.2--0.8 & 4.4 & -- \\
3 & \citet{Fang2019} & DES Y1 redMaGiC & galaxy shear (DES Y1) & 0.2--0.6 & 10.7--14.0 & -- \\
4 & \citet{Cai2017} & BOSS CMASS & Planck 2015 & 0.43--0.7 & 3.2 & -- \\
5 & \citet{Raghunathan2020} & BOSS CMASS & Planck 2018 & 0.43--0.7 & 5.3 & $1.10\pm0.21$ \\
6 & \citet{Vielzeuf2021} & DES Y1 redMaGiC & Planck 2015 & 0.2--0.65 & 4.1 & $0.72\pm0.17$ \\
7 & \citet{Kovacs2022} & DES Y3 redMaGiC & Planck & 0.15--0.8 & 6.6 & $0.79\pm0.12$ \\
8 & \citet{CamachoCiurana2024} & WISE--PS1 LRGs & Planck & 0.42--0.7 & 13.3 & $1.06\pm0.08$ \\
9 & \citet{Demirbozan2024} & DES Y3 LRGs (2D voids) & Planck & 0.2--0.8 & 5.9 & $1.02\pm0.17$ \\
10 & \citet{Sartori2025} & DESI Legacy Surveys DR9 LRGs & Planck 2018 & 0.35--0.95 & 14 & $1.016\pm0.054$ \\
11 & \citet{Toscano2026} & WH galaxy clusters & Planck PR4 & 0.1--0.5 & 5.4 & $1.50\pm0.34$ \\
12 & This work & DESI DR1 quasars & Planck PR4 + ACT DR6 & 1.0--2.0 & 7.5 & $1.09\pm0.14$ \\
\bottomrule
\end{tabular}
\tablefoot{The redshift column gives the range of the void sample; for \citet{Fang2019} the two S/N values belong to the two void samples. $A$ is the amplitude relative to the $\Lambda$CDM template of each analysis, defined with different simulations and void finders. \citet{Melchior2014} reported the first evidence of void lensing, with SDSS DR7 voids at $z<0.45$, without a quoted significance. \citet{Toscano2026} is in preparation; its amplitude is relative to voids found in the WebSky halos.}
\end{table*}

The positive convergence of the Sparkling voids is the CMB counterpart of a known feature of void profiles. Small voids in dense environments are overcompensated \citep{Sheth2004,Ceccarelli2013,Hamaus2014}, and galaxy-lensing studies of voids have measured the corresponding compensation walls \citep{Clampitt2015,Sanchez2017}. We are not aware of a CMB-lensing measurement that separates voids by their environment. The R/S split shows that both classes follow their own $\Lambda$CDM predictions, but the R-type voids are too few to constrain their profile, and the difference between the classes is not yet significant.

The Sparkling amplitude, $0.59\pm0.19$, is lower than unity at about $2\sigma$, in the same direction as the DES Y1 and Y3 values. Three facts argue against interpreting it as a physical deficit. ACT alone gives $0.94\pm0.21$, so the low value comes from PR4 and the two maps differ at $2\sigma$; the joint fit has a high $\chi^2$, which our error inflation absorbs only on average; and most Sparkling voids are shot noise, so their prediction depends on how faithfully the box proxy reproduces the selection of small, sparse voids, which is less certain than for the large Popcorn voids.

\subsection{Constraint on $S_8$ at $z\simeq1.5$}\label{sec:s8}

The lensing amplitude becomes a constraint on the amplitude of matter fluctuations once we know how the template depends on cosmology. The template is built from AbacusSummit halos that match the DR1 quasars in abundance and their clustering amplitude $b\,D(z)$ (Sec.~\ref{sec:box}); the clustering of the quasars measures the product $b\,\sigma_8(z)$, and the voids are found in the halos with the same finder and parameters as in the data. The quasar profile of the voids is fixed by the data, and the matter profile follows from it through the bias of the tracers inside voids, $\delta_{\rm m}\simeq\delta_{\rm g}/b_v$. If $\sigma_8$ changes while the measured clustering $b\,\sigma_8$ stays fixed, the bias changes by the inverse factor, and to first order the matter deficit of the voids scales as $\sigma_8$. The convergence carries a further factor $\Omega_{\rm m}$ from the Poisson equation (Eq.~\ref{eq:kappa}), so that
\begin{equation}
\frac{A}{A_{\Lambda{\rm CDM}}}=\frac{\Omega_{\rm m}\,\sigma_8}{(\Omega_{\rm m}\,\sigma_8)_{\rm fid}}.
\label{eq:s8scaling}
\end{equation}
The matter content of voids depends on $\sigma_8$ in the same way in the analyses of \citet{Nadathur2019} and \citet{Kovacs2022}. The comoving distances also depend on $\Omega_{\rm m}$, but they are fixed to the percent level by the DESI BAO measurements \citep{DESI2025DR2}, and we neglect this dependence.

With the ratio of the data to the $\Lambda$CDM prediction, $A/A_{\Lambda{\rm CDM}}=1.11\pm0.15\,({\rm stat})\pm0.13\,({\rm th})$, and the value $\sigma_8=0.808$ of the AbacusSummit cosmology \citep{Maksimova2021}, Eq.~(\ref{eq:s8scaling}) gives $\Omega_{\rm m}\sigma_8=0.283\pm0.050$. At the fiducial $\Omega_{\rm m}=0.3152$ this corresponds to
\begin{equation}
\begin{aligned}
\sigma_8&=0.90\pm0.12\,({\rm stat})\pm0.11\,({\rm th}),\\
S_8\equiv\sigma_8\left(\Omega_{\rm m}/0.3\right)^{0.5}&=0.92\pm0.12\,({\rm stat})\pm0.11\,({\rm th}),
\end{aligned}
\label{eq:s8}
\end{equation}
or $S_8=0.92\pm0.16$ with both errors combined. The conservative error raises the statistical error of $S_8$ from 0.12 to 0.14. At the effective redshift of the voids the growth factor relative to $z=0$ is 0.49, and the amplitude of fluctuations is $\sigma_8(z=1.52)=0.44\pm0.08$. If $\Omega_{\rm m}$ differs from the fiducial value at fixed $\Omega_{\rm m}\sigma_8$, $S_8$ scales as $\Omega_{\rm m}^{-1/2}$; an uncertainty of 0.01 in $\Omega_{\rm m}$ changes it by 1.6 percent, far below our error.

\begin{figure}
\centering
\includegraphics[width=\columnwidth]{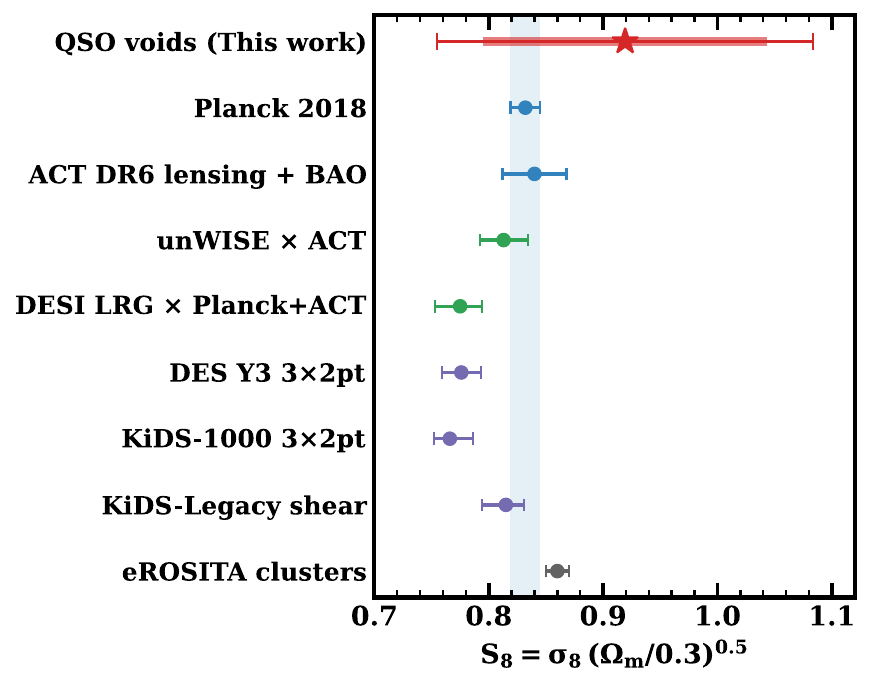}
\caption{$S_8$ from the CMB lensing of DESI DR1 quasar voids (red star; thick bar: statistical error; thin bar: total error including the 12 percent error of the template), derived at $\Omega_{\rm m}=0.3152$ with Eq.~(\ref{eq:s8scaling}). It is compared with the primary CMB \citep[Planck 2018;][shaded band]{Planck2018params}, CMB lensing \citep[ACT DR6 with BAO;][]{Madhavacheril2024}, cross-correlations of CMB lensing with galaxies \citep[unWISE $\times$ ACT and DESI LRGs $\times$ Planck and ACT;][]{Farren2024,Sailer2025}, galaxy weak lensing \citep[combined analyses of three two-point functions, 3$\times$2pt, in DES Y3 and the Kilo-Degree Survey, KiDS-1000, and KiDS-Legacy cosmic shear;][]{DESY3,Heymans2021,Wright2025}, and cluster counts \citep[extended Roentgen Survey with an Imaging Telescope Array, eROSITA;][]{Ghirardini2024}.}
\label{fig:s8}
\end{figure}

Figure~\ref{fig:s8} compares this value with measurements from the primary CMB, CMB lensing, cross-correlations, galaxy weak lensing, and cluster counts. It agrees with Planck 2018 \citep[$S_8=0.832\pm0.013$;][]{Planck2018params} within $0.5\sigma$ and with the DES Y3 and KiDS-1000 multi-probe analyses \citep[$0.776\pm0.017$ and $0.766^{+0.020}_{-0.014}$;][]{DESY3,Heymans2021}, the lowest values in the figure, within $0.9\sigma$. With an error of 18 percent, the void constraint cannot decide on the difference of about 8 percent between the CMB and the weak-lensing values \citep{Heymans2021}, but it comes from a different redshift and a different environment. It measures the matter in the emptiest regions at $z\simeq1.5$, where nonlinear clustering and baryonic feedback, two of the main modeling uncertainties of cosmic shear, are small, and where the cross-correlations of CMB lensing with galaxies have little weight.

Three limitations apply to this interpretation. Eq.~(\ref{eq:s8scaling}) assumes that the bias inside voids scales like the large-scale bias, which we have not simulated for other values of $\sigma_8$ \citep[see][]{Raghunathan2020}; the theoretical error of the template is as large as the statistical one, so the constraint improves only if the template improves, for instance with the AbacusSummit cosmology that differs only in $\sigma_8$; and $S_8$ follows from $\Omega_{\rm m}\sigma_8$ only with an external $\Omega_{\rm m}$. Within these limits, quasar voids provide the first void-based measurement of the amplitude of matter fluctuations at $z>1$.

\subsection{Forecast for DESI DR2 and the full survey}\label{sec:forecast}

The precision of void lensing grows with the number of real voids, and the DESI quasar sample will nearly double. To estimate what future data can achieve, we built a Fisher forecast calibrated on the present measurement. For a void of angular radius $\theta_v$ the convergence in harmonic space is $\tilde\kappa_v(L)=\theta_v^2W_\kappa(z_v)R_v\tilde\Sigma(L\theta_v)$, with $\tilde\Sigma$ the Hankel transform of the projected matter contrast, and the noise of a stack has two parts: the reconstruction noise $N_L$ of the map and the convergence $C_L$ of all the structure along the line of sight that is not associated with the void. Summing over the 1176 three-dimensional voids of the PR4 mask, 468 of them covered by ACT, we fix an efficiency factor so that the forecast for DR1 reproduces the measured errors; it absorbs the shot-noise voids, the two-dimensional voids, and the binning, so the forecast extrapolates the measured precision rather than giving a theoretical limit. We forecast the HSW parameters $\delta_c$ and $r_s$ and an amplitude that may evolve with redshift, $A(z)=A_0[(1+z)/2.5]^{\gamma}$, for which $\Lambda$CDM predicts $\gamma\simeq0$, assuming that the number of real voids grows in proportion to the number of quasars: 1.71 times DR1 for DR2 \citep{DESI2025DR2} and about 1.98 times for the full survey \citep{DESI2016}.

\begin{figure*}\centering
\includegraphics[width=0.82\textwidth]{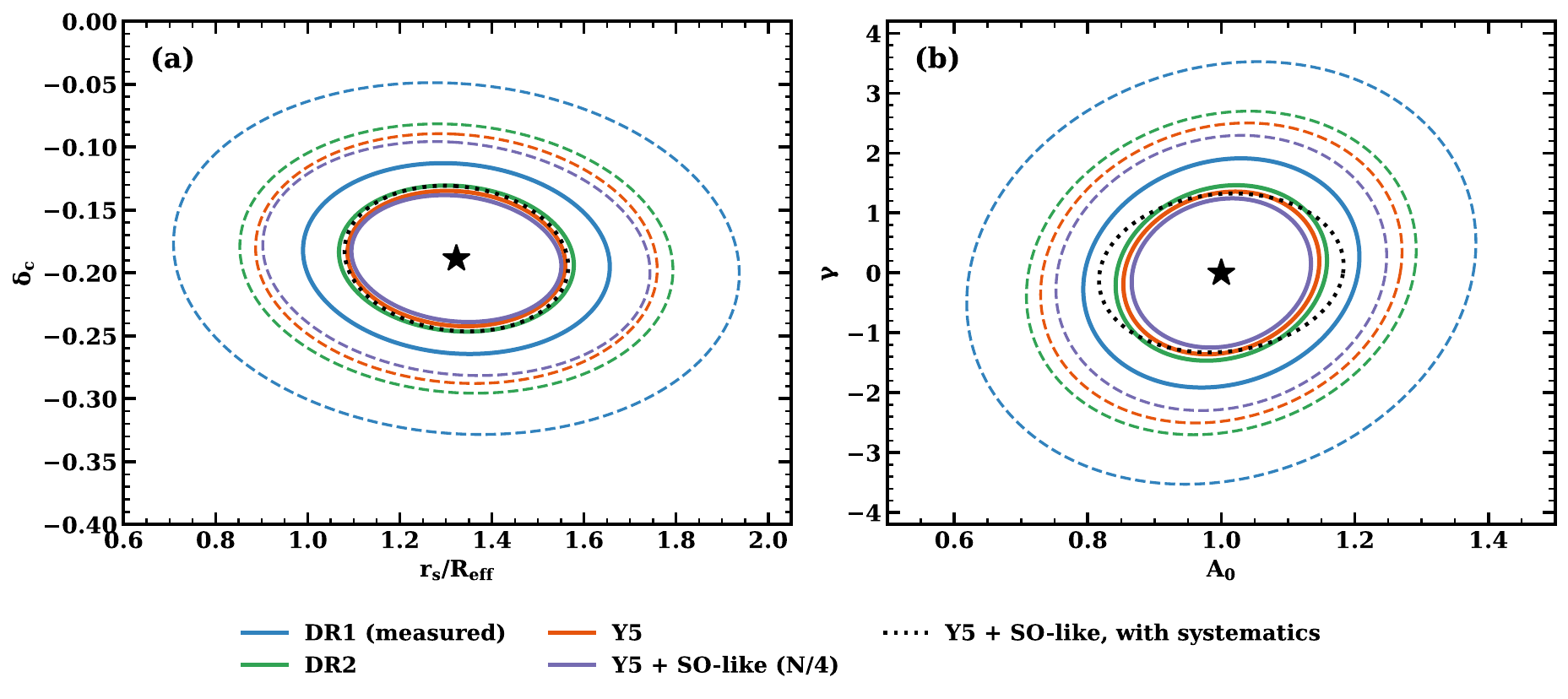}
\caption{Fisher forecast for the lensing of DESI quasar voids, calibrated on the DR1 measurement. (a) Central contrast $\delta_c$ and compensation radius $r_s/\Reff$ of the HSW matter profile; (b) amplitude $A_0$ and redshift slope $\gamma$. Solid and dashed ellipses are the 68 and 98 percent regions for DR1 with PR4 and ACT DR6 (blue), DR2 (green), the full survey (orange), and the full survey with a southern map with four times less noise than ACT DR6 (purple). The dotted black ellipse is the 68 percent region of the last case when a systematic error of 7.6 percent of the amplitude, which does not decrease with the number of voids, is added in quadrature. The stars mark the fiducial values.}
\label{fig:fisher}
\end{figure*}

We find that, with PR4 and ACT DR6, DR2 reduces the errors by a factor of 1.31, to $\sigma(\delta_c)=0.038$, $\sigma(r_s)=0.17\,\Reff$, and $\sigma(A)=0.10$, a signal-to-noise ratio of 9.7, and the full survey reaches 10.4 (Fig.~\ref{fig:fisher}). The redshift slope remains poorly constrained, $\sigma(\gamma)=0.90$ for the full survey. A map with four times less noise than ACT DR6, as expected from the Simons Observatory \citep{SO2019}, improves the errors by only 5--10 percent. This result is explained by the angular size of the voids: at $L\simeq\pi/\theta_v\simeq150$--250, where most of the information lies, the lensing of the line-of-sight structure exceeds the reconstruction noise, so the stack is limited by $C_L$ and not by $N_L$. Galaxy voids, which are smaller in angle and detected at higher multipoles, are in the opposite situation and benefit much more from maps with lower noise \citep{Raghunathan2020,PerezSar2026}. We conclude that for quasar voids the most effective improvements are a denser tracer sample, which increases the number of real voids much faster than the number of quasars (Sec.~\ref{sec:lum}), and a light-cone prediction that reduces the theoretical error of the template.

\section{Conclusions}\label{sec:conclusions}

We have performed a statistical analysis of the CMB-lensing signal of cosmic voids traced by the DESI DR1 quasars at $1<z<2$, near the peak of the lensing kernel, and compared it with the $\Lambda$CDM expectation for voids selected in the same way. These voids are underdense regions of the matter distribution at an epoch when the Universe was 3 to 6\,Gyr old, and their lensing measures the matter deficit, which the quasar counts constrain only through the tracer bias. Since quasars are sparse, the analysis relies on the calibration of shot-noise voids with the official DESI randoms and on null tests with eight DR1 quasar mocks. We have identified the voids with two independent finders, the refined Popcorn code and the spherical Sparkling code, measured their lensing on two CMB-lensing maps with independent noise, Planck PR4 and ACT DR6, and subtracted from every stack the signal of control voids found in the DESI random catalogs.

We can summarize the main results in the following conclusions. With the refined Popcorn finder at $\Dth=-0.7$ and $\Rshot=59\hMpc$ we find 1245 voids, of which $583\pm35$ are in excess of the random controls, and the DR1 quasar mocks contain the same number of voids at every radius. The minimum radius, where the size function changes from Poisson voids to real ones, is about 1.6 times the mean separation of the quasars.

Combining these voids with 1825 tomographic voids and stacking Planck PR4 and ACT DR6, with a covariance from 400 simulations per map, we detect a lensing amplitude of $1.09\pm0.14$ ($7.5\sigma$), including the noise of the covariance, relative to a template built from the quasar profile and the linear bias, for which the AbacusSummit proxy predicts 0.98. The mock voids, the ACT curl map, rotated catalogs, foreground-cleaned maps, and splits by five tracers of imaging systematics show no spurious signal, and thresholds of $-0.6$ and $-0.8$ change the number of voids by up to a factor of two but not the amplitude relative to $\Lambda$CDM (Sec.~\ref{sec:varydth}).

The convergence profile constrains the matter profile of the voids, $\delta_c=-0.21\pm0.05$ and $r_s=(1.34\pm0.16)\,\Reff$, in agreement with the box. Together with the void--quasar correlation, it gives the inverse of the quasar bias inside voids, $1/b_v=0.39\pm0.10$ ($b_v\simeq2.5$) after correcting the template for redshift-space distortions, consistent with the linear bias of quasars. We notice that the smaller spherical voids of the Sparkling sample give a positive convergence, as expected for overcompensated voids in dense environments, with an amplitude of $0.59\pm0.19$ relative to the $\Lambda$CDM prediction for the same selection and a matter profile that matches the simulated one; voids in overdense and underdense environments each follow their own prediction. The Sparkling voids above $60\hMpc$, which random catalogs at the full quasar density show to be mostly real, give $0.66\pm0.27$, consistent with the full catalog.

The 910 Sparkling voids that lie inside Popcorn voids show a negative convergence, in agreement with the prediction for R-type voids. This result suggests that the two catalogs describe the same underdensities at different scales: Popcorn measures the interior deficit of large underdensities, while the spherical finder fragments them and adds the overcompensated regions around small ones (Sec.~\ref{sec:overlap}).

We find that the lensing signal of quasar voids is set by the tracer density: in sparser samples the number of real voids decreases much faster than the number of quasars. Nevertheless, there is no dependence on luminosity, since at equal density the most luminous quasars, which are also the most biased, give neither more real voids nor a stronger signal than random subsamples. Finally, we argue that future quasar samples will benefit most from a higher density, even if the additional tracers are fainter.

We conclude that the voids found by the refined Popcorn finder at $1<z<2$ have the depth and the matter profile predicted by $\Lambda$CDM for voids selected in the same way, with a universal HSW shape \citep{Hamaus2014} and the R/S classification of voids in different environments \citep{Sheth2004,Ceccarelli2013}. The lensing amplitude agrees with the values found with galaxy voids at lower redshift in SDSS, DES, WISE, and the DESI Legacy Surveys \citep{Melchior2014,Clampitt2015,Sanchez2017,Raghunathan2020,Kovacs2022,Demirbozan2024,Sartori2025}, and it now covers the redshift range where the CMB-lensing kernel peaks; ours is the first detection of void lensing above $z=1$ (Fig.~\ref{fig:litlens}). With the scaling $A\propto\Omega_{\rm m}\sigma_8$, the amplitude gives $S_8=0.92\pm0.12\,({\rm stat})\pm0.11\,({\rm th})$ at $z\simeq1.5$, in agreement with Planck and, within $0.9\sigma$, with the DES Y3 and KiDS-1000 weak-lensing analyses (Sec.~\ref{sec:s8}). We also show that the measured matter profile is the input that the void size function \citep{Pisani2015,Contarini2022} and the void--galaxy cross-correlation \citep{Nadathur2019,Hamaus2020,Correa2022} require to use quasar voids for cosmology at $z>1$. The same catalogs can be used for the integrated Sachs--Wolfe effect \citep{Granett2008}, for the coherent motions of voids \citep{Lambas2016,Lares2017}, and for tests of modified gravity and massive neutrinos \citep{Cai2015,Massara2015,Kreisch2019}.

As a future extension of the current work, the DESI DR2 quasars, light-cone simulations with the DESI selection, and the higher-resolution maps of ACT, of the third-generation camera of the South Pole Telescope (SPT-3G), and of the Simons Observatory will allow the R/S split, the redshift evolution of the void profile, and the compensation walls of small voids to be measured with useful precision.

\begin{acknowledgments}
M.G.R. is partially supported by the Universidade Federal do ABC (UFABC, Brazil) and WFSA. We acknowledge support from the Consejo Nacional de Investigaciones Cient\'ificas y T\'ecnicas (CONICET, Argentina) under grant Proyecto de Investigaci\'on Plurianual (PIP) 11220250100796CO, and from the Secretar\'ia de Ciencia y Tecnolog\'ia de la Universidad Nacional de C\'ordoba (SECyT-UNC, Argentina) under grant Consolidar. F.T. holds a CONICET doctoral fellowship. This research uses data from the Dark Energy Spectroscopic Instrument (DESI) Data Release 1, from Planck, a mission of the European Space Agency, and from the Atacama Cosmology Telescope, as well as the AbacusSummit simulations.
\end{acknowledgments}

\section*{Data availability}
All the data used in this work are public. The DESI DR1 quasar clustering catalogs and their random catalogs (large-scale structure catalogs, version 1.5) are available from the DESI data portal \citep{DESI2025}, the Planck PR4 and 2018 lensing products from the PR4 repository and the Planck Legacy Archive \citep{Carron2022,Planck2018lens}, the ACT DR6 maps, masks, and 400 simulated reconstructions from the Legacy Archive for Microwave Background Data Analysis (LAMBDA) \citep{Qu2024,Madhavacheril2024}, and the AbacusSummit halo catalogs from their public release \citep{Maksimova2021}; the addresses are given in Sec.~\ref{sec:data}. Planck PR4 lensing simulations are not public, so the 400 Gaussian realizations we use are generated from the fiducial spectrum and the published noise curve, as described in Sec.~\ref{sec:maps}.

Both void finders are publicly available: Sparkling\footnote{\url{https://gitlab.com/andresruiz/Sparkling}} \citep{Ruiz2015,Ruiz2019} and the rewrite of Popcorn\footnote{\url{https://gitlab.com/void-research-labs/popcorn-void-finder}} \citep{Paz2023,Schachner2026}. The analysis uses only public Python packages: NumPy \citep{Harris2020}, SciPy \citep{Virtanen2020}, Astropy \citep{Astropy2022}, fitsio, healpy \citep{Zonca2019} with HEALPix \citep{Gorski2005}, CAMB \citep{Lewis2000}, and Matplotlib \citep{Hunter2007}.

\setlength{\bibsep}{5.2pt}

\appendix

\section{Robustness tests}\label{sec:apptests}

\begin{figure*}\centering
\includegraphics[width=0.88\textwidth]{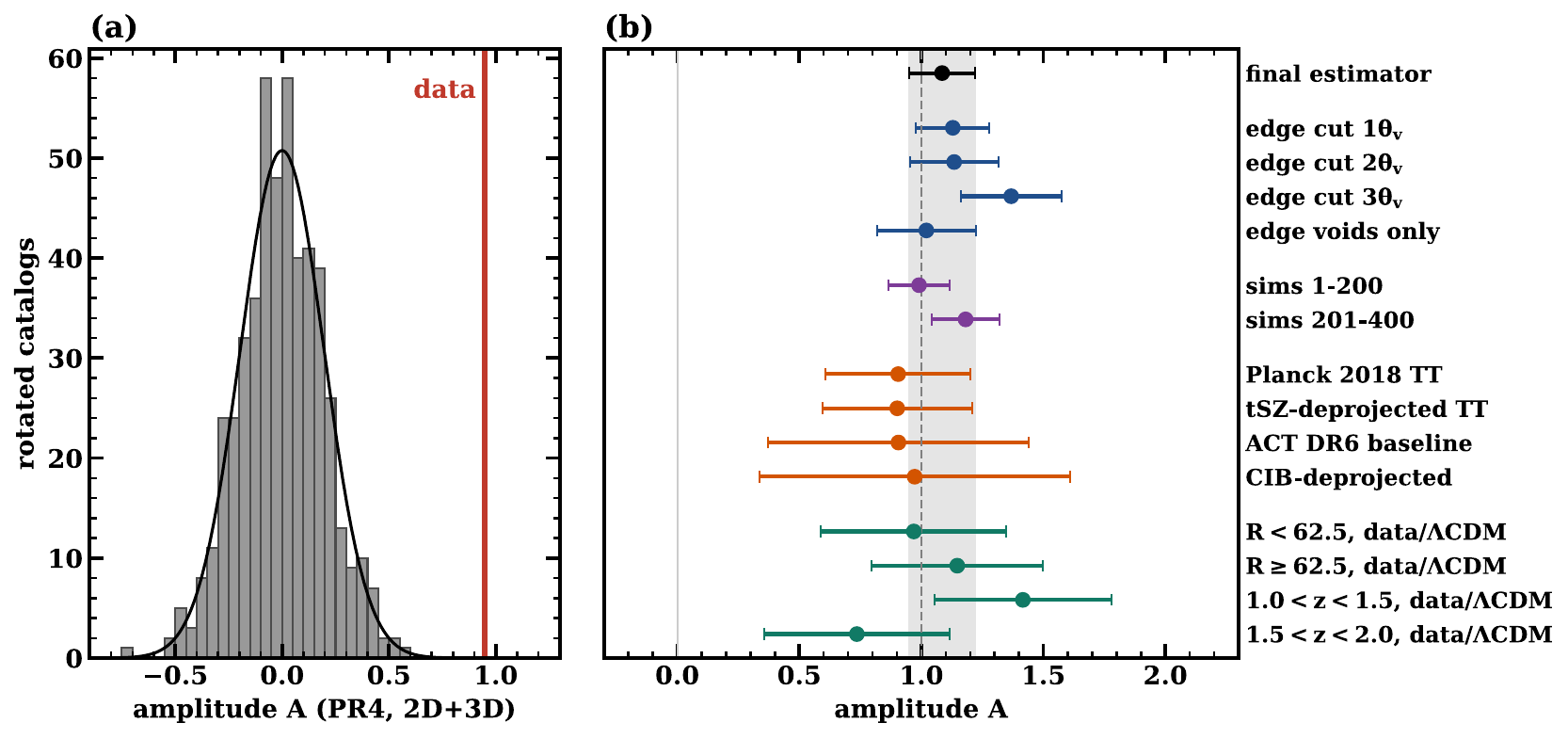}
\caption{Robustness tests of the Popcorn measurement. (a) Amplitudes of the 500 rotated catalogs stacked on the real PR4 map, fitted with the template and simulated covariance of the PR4 2D+3D data vector (histogram), with a Gaussian of the same standard deviation (black line) and the amplitude of the data (red line). (b) Amplitude of the final estimator (black, with its $1\sigma$ band in gray) and its value when voids near the edges of the footprint or of the CMB mask are removed (blue), with each half of the simulations as covariance (purple), and on pairs of maps that differ only in their treatment of foregrounds (orange; three-dimensional voids only). The green points are the ratios of the measured amplitude to the $\Lambda$CDM prediction in two bins of size and redshift. The dashed line marks $A=1$.}
\label{fig:tests}
\end{figure*}

Figure~\ref{fig:tests} collects the tests summarized in Sec.~\ref{sec:testsummary}: the distribution of the amplitudes of 500 rotated catalogs, and the amplitude obtained when voids near the edges of the footprint or of the CMB mask are removed, with each half of the simulations as covariance, and with maps that differ only in their treatment of foregrounds. None of them moves the amplitude by more than its error.

\end{document}